\documentclass[aps,pra,onecolumn, longbibliography]{revtex4-2}
\usepackage{verbatim}
\usepackage{dsfont} 
\usepackage{amsmath}
\usepackage{amsthm} 
\usepackage{enumerate}
\usepackage{graphicx}
\usepackage{mathtools}
\usepackage{mathrsfs}
\usepackage{braket} 
\usepackage{bm} 
\usepackage{amssymb} 
\usepackage{hyperref} 
\hypersetup{
	colorlinks=true,
	linkcolor=blue,
	citecolor=blue,
	unicode=true,          
}
\usepackage[capitalize,nameinlink]{cleveref}
\usepackage{blindtext}
\usepackage{latexsym}

\theoremstyle{plain}
\newtheorem{thm}{Theorem}
\newtheorem{fact}{Fact}

\newtheorem{prop}{Proposition}

\theoremstyle{definition}

\newtheorem{rmk}{Remark}
\theoremstyle{plain}

\crefname{rmk}{Remark}{Remarks}

\usepackage{appendix}

\newcommand{\ketbra}[2]{\left|#1 \rangle \langle #2 \right|}

\DeclareMathOperator{\Tr}{Tr}

\newcommand{\LL}{\mathcal{L}}
\newcommand{\hi}{\mathcal{H}} %Hilbert space H

\newcommand{\state}{\mathcal{S}} 
\newcommand{\1}{\mathds{1}}

\newcommand{\mc}[1]{\mathcal{#1}}

\newcommand{\N}{\mathbb N}
\newcommand{\R}{\mathbb R}

\newcommand{\C}{\mathbb C}

\usepackage[bbgreekl]{mathbbol}
\DeclareSymbolFontAlphabet{\mathbb}{AMSb}
\DeclareSymbolFontAlphabet{\mathbbl}{bbold}
\DeclareMathSymbol{\bbepsilon}{\mathord}{bbold}{"0F}%mathbb for Greek letters

\usepackage{calc} % dbtilde
\usepackage{accents}

\usepackage{pifont}% http://ctan.org/pkg/pifont
\usepackage[dvipsnames,table,xcdraw]{xcolor} 
\usepackage{textpos}
\usepackage[abs]{overpic}
\usepackage{diagbox}

\makeatletter
\newcommand{\oset}[3][0ex]{%
	\mathrel{\mathop{#3}\limits^{
			\vbox to#1{\kern-2\ex@
				\hbox{$\scriptstyle#2$}\vss}}}}
\makeatother
\usepackage{enumitem}

\begin{document}
	%%%%%%%%%%%%%%%%
	%%%%%%%%%%%%%%%%
	%%%%%%%%%%%%%%%%
	%%%%%%%%%%%%%%%%
	
	\title{A Tsirelson-type theorem for quantum-input Bell scenarios}
	
	%%%%%%%%%%%%%%%%%%	
	\author{Ryo Takakura$^{1,2}$}
	\email[]{takakura.ryo.qiqb@osaka-u.ac.jp}
	
	\author{Takayuki Miyadera$^{3}$}
	\email[]{takayuki.miyadera@mi.meijigakuin.ac.jp}
	
	\affiliation{$^{1}$Center for Quantum Information and Quantum Biology, The University of Osaka, 1-2 Machikaneyama, Toyonaka, Osaka 560-0043, Japan\looseness=-1}
	\affiliation{$^{2}$Department of Physics, Graduate School of Science, The University of Osaka, 1-1 Machikaneyama, Toyonaka, Osaka 560-0043, Japan\looseness=-1}
	
	\affiliation{$^{3}$Faculty of Mathematical Informatics, Meiji Gakuin University, 1518 Kamikurata-cho, Totsuka-ku, Yokohama, Kanagawa 244-8539, Japan\looseness=-1}

	%%%%%%%%%%%%%%%%
	
	\begin{abstract}
	Tsirelson's theorem shows that every bipartite quantum Bell correlation arising from binary measurements can be reproduced using a finite-dimensional maximally entangled state and local observables with norms at most one.
	We investigate an analogue of this result for quantum-input (q-input) Bell scenarios, where classical inputs are replaced by quantum states.
	We prove that every q-input correlation generated from $m$ quantum inputs for Alice and $n$ quantum inputs for Bob can be exactly reproduced for the same inputs using a maximally entangled state of local dimension $\lceil\sqrt{\min\{m,n\}}\rceil$.
	However, unlike in the ordinary Bell setting, such a simulation generally requires norm amplification.
	We further show that the required amplification can grow with the number of quantum inputs, regardless of the local dimension of the maximally entangled state.
	Our results reveal that quantum inputs expose a fundamental limitation of Tsirelson-type simulations that cannot be overcome simply by increasing the capacity of the shared quantum system.
\end{abstract}
	
	%%%%%%%%%%%%%%
	\maketitle
	
	%%%%%%%%%%%%%%%%%%%%%%
	%%%%%%%%%%%%%%%%%%%%%%
	%%%%%%%%%%%%%%%%%%%%%%
	%%%%%%%%%%%%%%%%%%%%%%
	\section{Introduction}
	\label{sec:introduction}
	
	Bell's theorem~\cite{Bell1964} reveals one of the most fundamental and striking ``non-classical'' features of quantum theory.
	It shows that quantum theory admits correlations that cannot be reproduced by local hidden-variable models.
	While structural aspects of Bell's theorem have been explored to clarify the foundations of quantum theory~\cite{Popescu1994,Pawlowski2009,Hall2010,Barrett2011,Puetz2014,Kimura2023,Takakura2025}, one of its most significant impacts lies in initiating the study of Bell correlations, in particular Bell nonlocality~\cite{Brunner2014}.
	The study of Bell nonlocality not only provides foundational insights, but also contributes to various branches of quantum information science \cite{Ekert1991,Acin2006,Wolf2009,Banik2013,Quintino2016,Hirsch2018,Ghosh2025,Plavala2025,Wiseman2007,Quintino2015,Vicente2014,Wolfe2020}.
	These developments naturally raise a fundamental question: what are the ultimate limitations imposed by quantum theory on Bell correlations?
	This question was addressed by Tsirelson~\cite{Tsirelson1980,Tsirelson1987} in the 1980s.
	In particular, Tsirelson showed that every bipartite quantum Bell correlation arising from binary observables can be reproduced using a finite-dimensional maximally entangled state and local observables constructed via Clifford algebra.
	The local dimension of the maximally entangled state is bounded solely by the numbers of measurement settings, while the local operators have norms at most one.
	From a modern perspective, Tsirelson's theorem can also be understood as describing two costs in quantum correlations: the dimension cost of the shared maximally entangled state and the spectral cost associated with the norms of the local observables.
	The theorem provides an exponential upper bound on the former in terms of the number of measurement settings, while requiring no norm amplification for the latter.

	Bell nonlocality has traditionally been closely associated with quantum entanglement~\cite{Einstein1935}.
	However, these two notions are not equivalent in the conventional Bell scenario.
	In fact, in the bipartite setting, although every pure entangled state violates a Bell inequality~\cite{Gisin1991,Gisin1992a}, some mixed entangled states admit local hidden-variable models~\cite{Werner1989,Barrett2002,Augusiak2014}.
	To address this gap, Buscemi introduced a generalization of the Bell scenario in which classical inputs are replaced by quantum states~\cite{PhysRevLett.108.200401}.
	In this quantum-input (or semiquantum) Bell scenario, Alice and Bob each perform a fixed joint measurement on a received quantum input and their share of a bipartite state.
	The ordinary Bell scenario is recovered when the input states are mutually orthogonal.
	Buscemi showed that every entangled state can exhibit nonlocality in this extended setting with suitable quantum inputs and local measurements~\cite{PhysRevLett.108.200401}.
	Since then, this framework has attracted considerable attention in the field of quantum information science~\cite{Branciard2013,Rosset2013,Shahandeh2017,Rosset2018,Schmid2020,PRXQuantum.2.020301,fgh1-gq8p}.

	Given these developments, it is natural to ask whether Tsirelson's theorem extends to quantum-input (q-input, for short) Bell scenarios.
	In this work, we investigate the dimension and spectral costs of reproducing arbitrary q-input correlations with a maximally entangled state, while keeping the input families fixed.
	We first prove a Tsirelson-type theorem showing that, for arbitrary families of $m$ quantum inputs for Alice and $n$ quantum inputs for Bob, every q-input correlation can be exactly reproduced using a maximally entangled state of local dimension $r=\lceil\sqrt{\min\{m,n\}}\rceil$.
	Moreover, the local operators for Alice and Bob can be chosen such that the product of their operator norms is at most $2r^2$.
	In this result, the dimension bound is optimal even when arbitrary shared states and local operators without norm constraints are allowed.
	On the other hand, unlike in the ordinary Bell scenario, an additional spectral cost due to norm amplification is generally unavoidable.
	Using the quantum XOR games~\cite{6597757}, we construct q-input correlations for which every maximally entangled simulation requires norm amplification that grows at least on the order of $\sqrt{\min\{m,n\}}$.
	Furthermore, norm amplification is necessary even with only two quantum inputs on each side, whereas it can always be avoided when $\min\{m,n\}=1$.
	Thus, in contrast to Tsirelson's theorem, which provides an exponential dimension bound without norm amplification, our result establishes a polynomial dimension bound for q-input correlations but generally requires an additional spectral cost.
	These findings reveal a fundamental limitation of Tsirelson-type simulations when classical inputs are replaced by quantum states.
	More broadly, our results demonstrate that quantum inputs introduce a fundamental constraint on quantum correlations that cannot be overcome by increasing the capacity of the shared quantum system as reflected in its Hilbert-space dimension.

	This paper is organized as follows.
	\cref{sec:Tsirelson} reviews Tsirelson's theorem in a form suitable for comparison with the q-input setting.
	\cref{sec:BNL} introduces q-input correlations and establishes the optimal dimension bound.
	\cref{sec:spectral-amplification} demonstrates the necessity of norm amplification, including the cases with only a few quantum inputs.
	\cref{sec:summary} summarizes our results and discusses future directions.

	%%%%%%%%%%%%%%%%%%%%%%
	%%%%%%%%%%%%%%%%%%%%%%
	%%%%%%%%%%%%%%%%%%%%%%
	%%%%%%%%%%%%%%%%%%%%%%
	%%%%%%%%%%%%%%%%%%%%%%
	%%%%%%%%%%%%%%%%%%%%%%
	%%%%%%%%%%%%%%%%%%%%%%
	%%%%%%%%%%%%%%%%%%%%%%
	
	\section{Tsirelson's theorem for ordinary Bell scenarios}
	\label{sec:Tsirelson}
	
	In the present work, we only consider finite-dimensional Hilbert spaces.
	For a Hilbert space $\hi$, let $\LL(\hi)$, $\LL_S(\hi)$, and $\state(\hi)$ denote the sets of all linear, self-adjoint, and density operators on $\hi$, respectively.
	We use $\|\cdot\|$ to express the operator norm.
	For details of the mathematics used here, we refer to \cite{Busch_quantummeasurement,heinosaari_ziman_2011}.

	Throughout this work, we restrict ourselves to the bipartite setting.
	We first recall the ordinary Bell scenario \cite{Bell1964,Brunner2014,Clauser1969}.
	Alice and Bob possess quantum systems $\mathrm{A}$ and $\mathrm{B}$, share a state $\rho_{\mathrm{AB}}\in\state(\hi_{\mathrm{A}}\otimes\hi_{\mathrm{B}})$, and receive classical inputs $s=1,\ldots,m$ and $t=1,\ldots,n$, respectively.
	Each input specifies a binary measurement, represented by a self-adjoint operator $P_{\mathrm{A}}^s$ or $Q_{\mathrm{B}}^t$ with $\|P_{\mathrm{A}}^s\|,\|Q_{\mathrm{B}}^t\|\leq1$.
	Here the subscripts denote the systems possessed by the respective parties.
	The corresponding correlation function is
	\begin{equation}
		c(s,t):=\Tr[(P_{\mathrm{A}}^s\otimes Q_{\mathrm{B}}^t)\rho_{\mathrm{AB}}],
		\label{eq:standard-correlation}
	\end{equation}
	and the set $\{c(s,t)\}_{s=1,t=1}^{m,n}$ forms a Bell correlation.
	Tsirelson's theorem characterizes this type of correlation.
	For comparison with the q-input setting, we state the following consequence in terms of a maximally-entangled realization.

	%%%%%%%%%%%%%%%
	\begin{fact}[Tsirelson's theorem~\cite{Tsirelson1980,Tsirelson1987}, excerpt]
		\label{fact:Tsirel}
		Let $m,n\in\N$ and set
		\begin{equation}
			d:=2^{\left\lfloor\frac{\min\{m,n\}}{2}\right\rfloor}.
			\label{eq:Tsirelson-dimension}
		\end{equation}
		Throughout, $\mathrm{R}$ and $\mathrm{R}'$ denote $d$-dimensional systems with $\hi_{\mathrm{R}}\simeq\hi_{\mathrm{R}'}\simeq\C^d$.
		Suppose that a real correlation matrix $\{c(s,t)\}_{s=1,t=1}^{m,n}$ admits a representation of the form \cref{eq:standard-correlation} with a state $\rho_{\mathrm{AB}}$ and self-adjoint operators satisfying $\|P_{\mathrm{A}}^s\|,\|Q_{\mathrm{B}}^t\|\leq1$.
		Then there exist self-adjoint operators $\widetilde P_{\mathrm{R}}^s, \widetilde Q_{\mathrm{R}'}^t\in\LL_S(\C^d)$ satisfying $\|\widetilde P_{\mathrm{R}}^s\|, \|\widetilde Q_{\mathrm{R}'}^t\|\leq1$ such that
		\begin{equation*}
			c(s,t)=\Tr[(\widetilde P_{\mathrm{R}}^s\otimes\widetilde Q_{\mathrm{R}'}^t)\ketbra{\Phi_d^+}{\Phi_d^+}_{\mathrm{R}\mathrm{R}'}]
		\end{equation*}
		for all $s=1,\ldots,m$ and $t=1,\ldots,n$, where
		\begin{equation*}
			\ket{\Phi_d^+}_{\mathrm{R}\mathrm{R}'}:=\frac1{\sqrt d}\sum_{j=1}^d\ket{j}_{\mathrm R}\ket{j}_{\mathrm R'}
		\end{equation*}
		is the maximally entangled state of local dimension $d$.
	\end{fact}
	%%%%%%%%%%%%%%%%%%
	The operators $\widetilde P_{\mathrm{R}}^s, \widetilde Q_{\mathrm{R}'}^t\in\LL_S(\C^d)$ can be chosen so that they satisfy $\{\widetilde P_{\mathrm{R}}^s, \widetilde P_{\mathrm{R}}^{s'}\}\propto\1_{\mathrm{R}}$ and $\{\widetilde Q_{\mathrm{R}'}^t, \widetilde Q_{\mathrm{R}'}^{t'}\}\propto\1_{\mathrm{R}'}$, where $\1$ is the identity operator and $\{X,Y\}:=XY+YX$ is the anti-commutator.
	These relations follow from the representation theory of Clifford algebras, but we omit the details.
	Clifford algebras also play a role in analyzing the extreme points of the quantum correlation set~\cite{Tsirelson1987}.
	We also note that, for the correlation considered here, the tensor-product and commuting-operator descriptions are equivalent~\cite{Tsirelson1980,Tsirelson1987}.
	The question of whether this equivalence holds for more general Bell correlations in infinite-dimensional settings, known as Tsirelson's problem, was subsequently investigated~\cite{NPA2007,NPA2008,Slofstra2020,Ji2020}.

	For the present work, two consequences are relevant.
	First, the dimension of the original shared state is irrelevant for reproducing the correlation; a maximally entangled state with local dimension given as \cref{eq:Tsirelson-dimension} suffices.
	In particular, when $m=n=2$ (the CHSH setting~\cite{Clauser1969}), the Bell state $\ket{\Phi_2^+}:=\frac1{\sqrt 2}(\ket{0}\!\ket{0}+\ket{1}\!\ket{1})$ and local single-qubit measurements are enough to reproduce any such correlation.
	In this sense, Tsirelson's theorem characterizes the limitations of Bell correlations achievable in quantum theory.
	Second, the simulating operators retain the unit norm bound.
	To summarize, these two properties concern the dimension cost of the shared maximally entangled state and the spectral cost associated with the norms of the simulating operators, respectively.
	The former is bounded exponentially in $\min\{m,n\}$, while no norm amplification is required for the latter.
	In the following sections, we will show that, for q-input correlations, the dimension cost admits a square-root bound in $\min\{m,n\}$, whereas norm amplification can entail an additional spectral cost.

	%%%%%%%%%%%%%%%%%%%%%
	%%%%%%%%%%%%%%%%%%%%%
	%%%%%%%%%%%%%%%%%%%%%
	%%%%%%%%%%%%%%%%%%%%%
	
	\section{Tsirelson-type theorem for q-input correlations}
	\label{sec:BNL}
	
	As in \cref{sec:Tsirelson}, we consider the bipartite setting.
	Let $\hi_{\mathrm{A}_0}$ and $\hi_{\mathrm{B}_0}$ be finite-dimensional Hilbert spaces.
	A \emph{q-input} family for Alice is a finite collection of density operators $\{\tau^s_{\mathrm{A}_0}\}_{s=1}^m\subset \mc S(\hi_{\mathrm{A}_0})$, and similarly Bob is provided with a family $\{\omega^t_{\mathrm{B}_0}\}_{t=1}^n\subset \mc S(\hi_{\mathrm{B}_0})$.
	These states need not be mutually orthogonal and hence need not be perfectly distinguishable.
	Together with fixed input families, a \emph{q-input Bell scenario} is specified by a finite-dimensional bipartite state $\rho_{\mathrm{AB}}\in\mc S(\hi_{\mathrm{A}}\otimes\hi_{\mathrm{B}})$ and self-adjoint operators $P_{\mathrm{A}_0\mathrm{A}}\in\mc L_S(\hi_{\mathrm{A}_0}\otimes\hi_{\mathrm{A}}), Q_{\mathrm{B}\mathrm{B}_0}\in\mc L_S(\hi_{\mathrm{B}}\otimes\hi_{\mathrm{B}_0})$ with $\|P_{\mathrm{A}_0\mathrm{A}}\|,\|Q_{\mathrm{B}\mathrm{B}_0}\|\le1$.
	This type of scenario was first introduced in Ref.~\cite{PhysRevLett.108.200401} to study the nonlocality of entangled quantum states.
	We refer to the triple $(\rho_{\mathrm{AB}},P_{\mathrm{A}_0\mathrm{A}},Q_{\mathrm{B}\mathrm{B}_0})$ as a \emph{strategy}.
	It generates the q-input correlation $\{c_\mathrm q(s,t)\}_{s=1,t=1}^{m,n}$ as
	\begin{equation}
		c_\mathrm q(s,t)
		:=
		\Tr\left[
		(P_{\mathrm{A}_0\mathrm{A}}\otimes Q_{\mathrm{B}\mathrm{B}_0})
		(\tau^s_{\mathrm{A}_0}\otimes\rho_{\mathrm{AB}}\otimes\omega^t_{\mathrm{B}_0})
		\right].
		\label{eq:Buscemi-correlation}
	\end{equation}
	We note that the ordinary Bell scenarios introduced in \cref{sec:Tsirelson} are special examples of this scheme.
	In fact, we can take mutually orthogonal input states, i.e.,
	\begin{equation}
		\tau^s_{\mathrm{A}_0}=\ketbra{s}{s}_{\mathrm{A}_0},\quad \omega^t_{\mathrm{B}_0}=\ketbra{t}{t}_{\mathrm{B}_0}
	\end{equation}
	satisfying $\braket{s'|s}=\delta_{ss'},\braket{t'|t}=\delta_{tt'}$, and choose the operators as
	\begin{equation}
		P_{\mathrm{A}_0\mathrm{A}}=\sum_{s=1}^m \ketbra{s}{s}_{\mathrm{A}_0}\otimes P_{\mathrm{A}}^s,\quad
		Q_{\mathrm{B}\mathrm{B}_0}=\sum_{t=1}^n Q_{\mathrm{B}}^t\otimes\ketbra{t}{t}_{\mathrm{B}_0}
	\end{equation}
	to obtain
	\[
	c_\mathrm q(s,t)=\Tr[(P_{\mathrm{A}}^s\otimes Q_{\mathrm{B}}^t)\rho_{\mathrm{AB}}].
	\]
	This implies that, while in the ordinary Bell scenario the inputs are represented by orthogonal states corresponding to classical labels, the q-input scenario considers arbitrary quantum states.

	Motivated by Tsirelson's theorem, we are interested in reproducing the q-input correlation \cref{eq:Buscemi-correlation} using a maximally entangled shared state.
	Let $\hi_{\mathrm{R}}\simeq\hi_{\mathrm{R}'}\simeq\C^d$ and
	\begin{equation}
		\ket{\Phi_d^+}_{\mathrm{R}\mathrm{R}'}
		:=
		\frac{1}{\sqrt d}
		\sum_{j=1}^d
		\ket{j}_{\mathrm{R}}\ket{j}_{\mathrm{R}'}
	\end{equation}
	be the maximally entangled state of local dimension $d$.
	Keeping the input families $\{\tau^s_{\mathrm{A}_0}\}_{s=1}^m$ and $\{\omega^t_{\mathrm{B}_0}\}_{t=1}^n$ fixed, we say that $(\ket{\Phi_d^+}_{\mathrm{R}\mathrm{R}'},\widetilde P_{\mathrm{A}_0\mathrm{R}},\widetilde Q_{\mathrm{R}'\mathrm{B}_0})$ \emph{simulates} $(\rho_{\mathrm{AB}},P_{\mathrm{A}_0\mathrm{A}},Q_{\mathrm{B}\mathrm{B}_0})$ if
	\begin{equation*}
		\Tr\!\left[
		(\widetilde P_{\mathrm{A}_0\mathrm{R}}\otimes
		\widetilde Q_{\mathrm{R}'\mathrm{B}_0})
		(\tau^s_{\mathrm{A}_0}\otimes
		\ketbra{\Phi_d^+}{\Phi_d^+}_{\mathrm{R}\mathrm{R}'}\otimes
		\omega^t_{\mathrm{B}_0})
		\right]
		=
		c_\mathrm q(s,t)
		\label{eq:ME-simulation}
	\end{equation*}
	for every $s=1,\ldots,m$ and $t=1,\ldots,n$, where $\widetilde P_{\mathrm{A}_0\mathrm{R}}\in\LL_S(\hi_{\mathrm{A}_0}\otimes\hi_{\mathrm{R}})$ and	$\widetilde Q_{\mathrm{R}'\mathrm{B}_0}\in\LL_S(\hi_{\mathrm{R}'}\otimes\hi_{\mathrm{B}_0})$.
	Note that these simulating operators are not required to have norms at most one.
	This relaxation distinguishes our simulation scheme from the ordinary setting, in which the unit norm bound can always be preserved.
	We now ask how large the local dimension $d$ of the maximally entangled state $\ket{\Phi_d^+}$ must be to simulate arbitrary q-input correlations.
	More precisely, we seek a bound on $d$ that depends only on the numbers $m,n$ of quantum inputs.
	The following theorem is our main result.
	
	%%%%%%%%%
	\begin{thm}[A Tsirelson-type theorem for q-input correlations]
		\label{thm:Bus-Tsirel}
		Let $m,n\in\N$ and set $r:=\lceil\sqrt{\min\{m,n\}}\rceil$.
		Throughout, $\mathrm{R}$ and $\mathrm{R}'$ denote $r$-dimensional systems with
		$\hi_{\mathrm{R}}\simeq\hi_{\mathrm{R}'}\simeq\C^r$.
		\begin{itemize}
			\item[(1)]
			Given any $m$ quantum inputs for Alice and $n$ quantum inputs for Bob, every finite-dimensional strategy
			$(\rho_{\mathrm{AB}},P_{\mathrm{A}_0\mathrm{A}},Q_{\mathrm{B}\mathrm{B}_0})$ with $\|P_{\mathrm{A}_0\mathrm{A}}\|,\|Q_{\mathrm{B}\mathrm{B}_0}\|\le1$
			can be simulated using the maximally entangled state $\ket{\Phi_r^+}_{\mathrm{R}\mathrm{R}'}$ of local dimension $r$ and self-adjoint operators $\widetilde P_{\mathrm{A}_0\mathrm{R}}$ and $\widetilde Q_{\mathrm{R}'\mathrm{B}_0}$ satisfying
			\begin{equation}
				\|\widetilde P_{\mathrm{A}_0\mathrm{R}}\|\cdot
				\|\widetilde Q_{\mathrm{R}'\mathrm{B}_0}\|\le 2r^2.
				\label{eq:Bus-Tsirel-upper}
			\end{equation}
			
			\item[(2)]
			The dimension bound $r=\lceil\sqrt{\min\{m,n\}}\rceil$ is optimal;
			there exist $m$ quantum inputs for Alice, $n$ quantum inputs for Bob, and a strategy $(\rho_{\mathrm{R}\mathrm{R}'},P_{\mathrm{A}_0\mathrm{R}},Q_{\mathrm{R}'\mathrm{B}_0})$ with
			$\hi_{\mathrm{R}}\simeq\hi_{\mathrm{R}'}\simeq\C^r$ and $\|P_{\mathrm{A}_0\mathrm{R}}\|=\|Q_{\mathrm{R}'\mathrm{B}_0}\|=1$
			such that, for every integer $1\le u<r$, there exist no shared state $\widetilde\rho_{\mathrm{U}\mathrm{U}'}\in\mc S(\hi_{\mathrm{U}}\otimes\hi_{\mathrm{U}'})$ and self-adjoint operators $\widetilde P_{\mathrm{A}_0\mathrm{U}},\widetilde Q_{\mathrm{U}'\mathrm{B}_0}$ with $\hi_{\mathrm{U}}\simeq\hi_{\mathrm{U}'}\simeq\C^u$ satisfying
			\begin{equation}
				\Tr\left[
				(P_{\mathrm{A}_0\mathrm{R}}\otimes Q_{\mathrm{R}'\mathrm{B}_0})
				(\tau^s_{\mathrm{A}_0}\otimes\rho_{\mathrm{R}\mathrm{R}'}\otimes\omega^t_{\mathrm{B}_0})
				\right]
				=
				\Tr\!\left[
				(\widetilde P_{\mathrm{A}_0\mathrm{U}}\otimes\widetilde Q_{\mathrm{U}'\mathrm{B}_0})
				(\tau^s_{\mathrm{A}_0}\otimes\widetilde\rho_{\mathrm{U}\mathrm{U}'}\otimes\omega^t_{\mathrm{B}_0})
				\right]
			\end{equation}
			for all $s=1,\ldots,m$ and $t=1,\ldots,n$, even when no norm
			constraint is imposed on $\widetilde P_{\mathrm{A}_0\mathrm{U}}$ and $\widetilde Q_{\mathrm{U}'\mathrm{B}_0}$.
		\end{itemize}
	\end{thm}
	%%%%%%%%%%%%%%%

	This theorem gives a Tsirelson-type bound on the dimension cost for q-input scenarios.
	Following Tsirelson's result (\cref{fact:Tsirel}), it reveals that the local dimension $r=\lceil\sqrt{\min\{m,n\}}\rceil$ is necessary and sufficient for a maximally entangled state to simulate all q-input correlations with $m$ and $n$ quantum inputs.
	For example, all q-input correlations with $m=n=2$ can be reproduced using the Bell state $\ket{\Phi_2^+}$ and suitable self-adjoint operators.
	In this sense, \cref{thm:Bus-Tsirel} characterizes the limitations of q-input correlations, similarly to Tsirelson's theorem for ordinary Bell correlations.
	Although our theorem shares Tsirelson's original motivation, the simulation may involve a spectral cost due to norm amplification of the simulating operators.
	Here the spectral cost is given by the product of their operator norms as in \cref{eq:Bus-Tsirel-upper}.
	This major difference is further discussed in the subsequent section.
	We also remark that our proof does not use Clifford algebras, and the resulting construction fails to recover Tsirelson's unit-norm bound even when the input states are classical (orthogonal).
	This difference is also reflected in the dimension bounds; Tsirelson's bound is exponential in $\min\{m,n\}$, whereas ours grows as its square root, without imposing the unit norm bound on the simulating operators.

	%%%%%%%%%%%%%%%%
	\begin{proof}[Proof of \cref{thm:Bus-Tsirel}]
		Without loss of generality, assume $m\le n$ so that $r=\lceil\sqrt m\rceil$.
		In the following, we often omit subscripts denoting the systems
		when they are clear from the context.
		
		%%%%%%%%%%%%%%%%%
		(1)
		Define real-linear maps $M_{\mathrm{A}}:\LL_S(\hi_{\mathrm{A}_0})\to\LL_S(\hi_{\mathrm{A}}),~N_{\mathrm{B}}:\LL_S(\hi_{\mathrm{B}_0})\to\LL_S(\hi_{\mathrm{B}})$ by
		\begin{equation}
			\label{eq:MN}
			M_{\mathrm{A}}(X):=\Tr_{\mathrm{A}_0}\Bigl[
			P_{\mathrm{A}_0\mathrm{A}}(X_{\mathrm{A}_0}\otimes\1_{\mathrm{A}})\Bigr],
			\quad
			N_{\mathrm{B}}(Y):=\Tr_{\mathrm{B}_0}\Bigl[
			Q_{\mathrm{B}\mathrm{B}_0}(\1_{\mathrm{B}}\otimes Y_{\mathrm{B}_0})\Bigr].
		\end{equation}
		For input states, we simply write $M_{\mathrm{A}}^s:=M_{\mathrm{A}}(\tau^s)$ and $N_{\mathrm{B}}^t:=N_{\mathrm{B}}(\omega^t)$, so that we have $c_\mathrm q(s,t)=\Tr[(M_{\mathrm{A}}^s\otimes N_{\mathrm{B}}^t)\rho_{\mathrm{AB}}]$.
		Let
		\begin{equation}
			\mc V_{\mathrm{A}}:=\operatorname{span}_{\R}\{M_{\mathrm{A}}^1,\ldots,M_{\mathrm{A}}^m\},
			\label{eq:dim_span}
		\end{equation}
		equipped with the real semi-inner product
		\begin{equation*}
			(X,Y)_{\rho_{\mathrm{A}}}:=\operatorname{Re}\Tr[\rho_{\mathrm{A}} XY],
		\end{equation*}
		where $\rho_{\mathrm{A}}:=\Tr_{\mathrm{B}}[\rho_{\mathrm{AB}}]$.
		Quotienting out the null space $\mc Z_{\mathrm{A}}:=\{X\in\mc V_{\mathrm{A}}\mid (X,X)_{\rho_{\mathrm{A}}}=0\}$,
		we have a real inner-product space $\mc V_{\mathrm{A}}/\mc Z_{\mathrm{A}}$.
		Let us choose representatives $\{E_{\mathrm{A}}^i\}_{i=1}^q\subset\mc V_{\mathrm{A}}$ of a CONS of $\mc V_{\mathrm{A}}/\mc Z_{\mathrm{A}}$, where $q:=\dim_{\R}(\mc V_{\mathrm{A}}/\mc Z_{\mathrm{A}})\le m\le r^2$, and set
		\begin{equation*}
			a_i^s:=(E_{\mathrm{A}}^i,M_{\mathrm{A}}^s)_{\rho_{\mathrm{A}}},
			\quad
			b_i^t:=\Tr[(E_{\mathrm{A}}^i\otimes N_{\mathrm{B}}^t)\rho_{\mathrm{AB}}].
		\end{equation*}
		Since $\Tr[\rho_{\mathrm{A}}(M_{\mathrm{A}}^s-\sum_{i=1}^q a_i^s E_{\mathrm{A}}^i)^2]=0$, the Cauchy--Schwarz inequality gives
		\begin{equation*}
			c_\mathrm q(s,t)=\sum_{i=1}^q a_i^s b_i^t.
			\label{eq:real-factorization}
		\end{equation*}
		By the Riesz representation theorem for the real Hilbert--Schmidt spaces $\LL_S(\hi_{\mathrm{A}_0})$ and $\LL_S(\hi_{\mathrm{B}_0})$, there exist unique self-adjoint operators
		$A_{\mathrm{A}_0}^i$ and $B_{\mathrm{B}_0}^i$ satisfying
		\begin{equation}
			\label{eq:Riesz}
			\Tr[A_{\mathrm{A}_0}^i X_{\mathrm{A}_0}]=(E_{\mathrm{A}}^i,M_{\mathrm{A}}(X))_{\rho_{\mathrm{A}}},
			\quad
			\Tr[B_{\mathrm{B}_0}^i Y_{\mathrm{B}_0}]
			=\Tr[(E_{\mathrm{A}}^i\otimes N_{\mathrm{B}}(Y))\rho_{\mathrm{AB}}]
		\end{equation}
		for every self-adjoint $X$ and $Y$.
		In particular, $a_i^s=\Tr[A_{\mathrm{A}_0}^i\tau_{\mathrm{A}_0}^s]$ and $b_i^t=\Tr[B_{\mathrm{B}_0}^i\omega_{\mathrm{B}_0}^t]$.
		We take a CONS $\{H_{\mathrm{R}}^i\}_{i=1}^{r^2}$ of $\LL_S(\C^r)$ with respect to the Hilbert--Schmidt inner product.
		It satisfies $\sum_{i=1}^{r^2}(H_{\mathrm{R}}^i)^2=r\1_{\mathrm{R}}$ and thus
		\begin{equation*}
			\sum_{i=1}^q(H_{\mathrm{R}}^i)^2\le r\1_{\mathrm{R}}.
			\label{eq:Hermitian-subset-square}
		\end{equation*}
		Define self-adjoint operators
		\begin{equation*}
			\widetilde P_{\mathrm{A}_0\mathrm{R}}
			:=\sum_{i=1}^q A_{\mathrm{A}_0}^i\otimes(H_{\mathrm{R}}^i)^T,
			\quad
			\widetilde Q_{\mathrm{R}'\mathrm{B}_0}
			:=r\sum_{i=1}^q H_{\mathrm{R}'}^i\otimes B_{\mathrm{B}_0}^i,
		\end{equation*}
		where $^T$ denotes the transpose in the basis defining $\ket{\Phi_r^+}_{\mathrm{R}\mathrm{R}'}$ and $H_{\mathrm{R}'}^i$ is the copy of $H_{\mathrm{R}}^i$ on $\hi_{\mathrm{R}'}$.
		Using the identity
		\begin{equation}
			\Tr\!\left[(A_{\mathrm{R}}\otimes B_{\mathrm{R}'})
			\ketbra{\Phi_r^+}{\Phi_r^+}_{\mathrm{R}\mathrm{R}'}\right]
			=\frac1r\Tr[A^T B]
			\label{eq:ME_transpose}
		\end{equation}
		and $\Tr[H_{\mathrm{R}}^i H_{\mathrm{R}}^j]=\delta_{ij}$, we obtain
		\begin{align*}
			\Tr\!\left[
			(\widetilde P_{\mathrm{A}_0\mathrm{R}}\otimes\widetilde Q_{\mathrm{R}'\mathrm{B}_0})
			\bigl(\tau_{\mathrm{A}_0}^s\otimes
			\ketbra{\Phi_r^+}{\Phi_r^+}_{\mathrm{R}\mathrm{R}'}\otimes\omega_{\mathrm{B}_0}^t\bigr)
			\right]
			=\sum_{i=1}^q a_i^s b_i^t=c_\mathrm q(s,t).
			\label{eq:new-simulator-exactness}
		\end{align*}
		It remains to estimate the operator norms.
		We introduce a $q\times q$ complex matrix
		\begin{equation*}
			G:=\bigl(\Tr[\rho_{\mathrm{A}} E_{\mathrm{A}}^i E_{\mathrm{A}}^j]\bigr)_{i,j=1}^q.
		\end{equation*}
		It is easy to see $G\ge0$ and $G+G^T=2\1_q$, and thus $0\le G\le2\1_q$.
		We also need a unital completely positive map $\mc E_\rho^S:
		\LL(\hi_{\mathrm{A}}\otimes\hi_{\mathrm{B}}\otimes\hi_{\mathrm{S}})\to\LL(\hi_{\mathrm{S}})$ for any auxiliary system $S$ defined by
		\begin{equation*}
			\mc E_\rho^S(Z_{\mathrm{ABS}})=
			\Tr_{\mathrm{AB}}[(\rho_{\mathrm{AB}}\otimes\1_{\mathrm{S}})Z_{\mathrm{ABS}}].
		\end{equation*}
		Because
		\begin{align*}
			(E_{\mathrm{A}}^i,M_{\mathrm{A}}(X))_{\rho_{\mathrm{A}}}
			=\operatorname{Re}\Tr[(\rho_{\mathrm{AB}}\otimes X_{\mathrm{A}_0})E_{\mathrm{A}}^iP_{\mathrm{A}_0\mathrm{A}}]
			=\Tr\!\left[
			X_{\mathrm{A}_0}\,\frac12\mc E_\rho^{A_0}
			(E_{\mathrm{A}}^iP_{\mathrm{A}_0\mathrm{A}}+P_{\mathrm{A}_0\mathrm{A}}E_{\mathrm{A}}^i)\right]
		\end{align*}
		and
		\begin{align*}
			\Tr[(E_{\mathrm{A}}^i\otimes N_{\mathrm{B}}(Y))\rho_{\mathrm{AB}}]=\Tr[Y_{\mathrm{B}_0}\mc E_\rho^{B_0}(E_{\mathrm{A}}^iQ_{\mathrm{B}\mathrm{B}_0})], 
		\end{align*}
		\cref{eq:Riesz} implies
		\begin{equation*}
			A_{\mathrm{A}_0}^i
			=\frac12\,\mc E_\rho^{A_0}
			(E_{\mathrm{A}}^iP_{\mathrm{A}_0\mathrm{A}}+P_{\mathrm{A}_0\mathrm{A}}E_{\mathrm{A}}^i),
			\quad
			B_{\mathrm{B}_0}^i
			=\mc E_\rho^{B_0}(E_{\mathrm{A}}^iQ_{\mathrm{B}\mathrm{B}_0}).
		\end{equation*}
		Consequently,
		\begin{align*}
			&\widetilde P_{\mathrm{A}_0\mathrm{R}}
			=
			\frac12\left\{
			\mc E_\rho^{A_0R}\Bigl[
			\Bigl(\sum_{i=1}^q E_{\mathrm{A}}^i\otimes(H_{\mathrm{R}}^i)^T\Bigr)
			P_{\mathrm{A}_0\mathrm{A}}\Bigr]
			+
			\mc E_\rho^{A_0R}\Bigl[
			P_{\mathrm{A}_0\mathrm{A}}	\Bigl(\sum_{i=1}^q E_{\mathrm{A}}^i\otimes(H_{\mathrm{R}}^i)^T\Bigr)\Bigr]
			\right\},
			\\
			&\widetilde Q_{\mathrm{R}'\mathrm{B}_0}
			=r\,\mc E_\rho^{R'B_0}\!\Bigl[
			\sum_{i=1}^q H_{\mathrm{R}'}^i\otimes E_{\mathrm{A}}^iQ_{\mathrm{B}\mathrm{B}_0}\Bigr].
		\end{align*}
		We first evaluate the norm of $	\widetilde P_{\mathrm{A}_0\mathrm{R}}$.
		The triangle inequality and the operator Cauchy--Schwarz inequality $\|\mc E^S_\rho(X^\dagger Y)\|^2
		\le\|\mc E^S_\rho(X^\dagger X)\|\,\|\mc E^S_\rho(Y^\dagger Y)\|$ for the CP map $\mc E^S_\rho$ yield
		\begin{align*}
			\Bigl\|\widetilde P_{\mathrm{A}_0\mathrm{R}}\Bigr\|^2
			&\le
			\Bigl\|
			\mc E_\rho^{A_0R}\Bigl[
			\Bigl(\sum_{i=1}^q E_{\mathrm{A}}^i\otimes(H_{\mathrm{R}}^i)^T\Bigr)
			P_{\mathrm{A}_0\mathrm{A}}
			\Bigr]
			\Bigr\|^2\\
			&\le
			\Bigl\|
			\mc E_\rho^{A_0R}\Bigl[
			\Bigl(\sum_{i=1}^q E_{\mathrm{A}}^i\otimes(H_{\mathrm{R}}^i)^T\Bigr)^2
			\Bigr]
			\Bigr\|\,
			\Bigl\|\mc E_\rho^{A_0R}(P_{\mathrm{A}_0\mathrm{A}}^2)\Bigr\|\\
			&\leq
			\Bigl\|
			\mc E_\rho^{A_0R}\Bigl[
			\Bigl(\sum_{i=1}^q E_{\mathrm{A}}^i\otimes(H_{\mathrm{R}}^i)^T\Bigr)^2
			\Bigr]
			\Bigr\|\\
			&=
			\Bigl\|
			\sum_{i,j=1}^q G_{ij}(H_{\mathrm{R}}^i)^T(H_{\mathrm{R}}^j)^T
			\Bigr\|
			\le2r,
		\end{align*}
		where we used $\mc E_\rho^{A_0R}(P_{\mathrm{A}_0\mathrm{A}}^2)\le\1_{\mathrm{A}_0\mathrm{R}}$, $\sum_{i=1}^q(H_{\mathrm{R}}^i)^2\le r\1_{\mathrm{R}}$, and $G\le2\1_q$.
		Similarly, we can derive
		\begin{equation*}
			\Bigl\|\widetilde Q_{\mathrm{R}'\mathrm{B}_0}\Bigr\|^2
			\le r^2
			\Bigl\|
			\sum_{i,j=1}^q G_{ij}H_{\mathrm{R}'}^iH_{\mathrm{R}'}^j
			\Bigr\|
			\le2r^3,
		\end{equation*}
		and therefore \cref{eq:Bus-Tsirel-upper} follows.

		%%%%%%%%%%%%%%%%%
		(2)
		Let $\hi_{\mathrm{A}_0}\simeq\hi_{\mathrm{B}_0}\simeq\C^r$. 
		Since $m\le r^2$, we can find a set of $m$ linearly independent density matrices $\{\rho^k\}_{k=1}^m$ in $\state(\C^r)$. 
		Let us introduce a real vector space $\operatorname{span}_{\R}\{\rho^k\}_{k=1}^m 
		\subset \LL_S(\C^r)$ and its CONS $\{\Lambda^k\}_{k=1}^{m}$	with respect to the Hilbert-Schmidt inner product.
		We can extend it to a CONS $\{\Lambda^k\}_{k=1}^{r^2}$ of $\LL_S(\C^r)$.
		Using the states $\{\rho^k\}_{k=1}^m$, we construct Alice's input 
		$\{\tau_{\mathrm{A}_0}^s\}_{s=1}^m$ and Bob's input
		$\{\omega_{\mathrm{B}_0}^t\}_{t=1}^n$ respectively as 
		\begin{equation*}
			\label{eq:tau_omega}
			\tau_{\mathrm{A}_0}^s= 
			\rho^s_{\mathrm{A}_0}\ \ (s=1,\ldots,m),
			\qquad 
			\omega_{\mathrm{B}_0}^t= 
			\left\{ 
			\begin{aligned} 
				&\rho^t_{\mathrm{B}_0}&&(t=1,\ldots,m)\\ 
				&\rho^1_{\mathrm{B}_0}&&(t>m), 
			\end{aligned} 
			\right. 
		\end{equation*}
		where the subscripts were added to the operators $\{\rho^k\}_{k=1}^{m}$ to explicitly show the systems.
		As the shared state $\rho_{\mathrm{R}\mathrm{R}'}$ and self-adjoint operators $P_{\mathrm{A}_0\mathrm{R}},Q_{\mathrm{R}'\mathrm{B}_0}$, 
		we take the maximally entangled state 
		\begin{equation*} 
			\ket{\Phi^+_r}\bra{\Phi^+_r}_{\mathrm{R}\mathrm{R}'} 
			= 
			\frac{1}{r} 
			\sum_{l,k=1}^{r} 
			\ket{l}\bra{k}_{\mathrm{R}} 
			\otimes 
			\ket{l}\bra{k}_{\mathrm{R}'} 
		\end{equation*} 
		on $\C^r\otimes\C^r$ and
		\begin{equation*}
			P_{\mathrm{A}_0\mathrm{R}}
			:=
			\frac{1}{r}
			\sum_{i=1}^{r^2}
			\Lambda^i_{\mathrm{A}_0}\otimes(\Lambda^i_{\mathrm{R}})^T,
			\quad
			Q_{\mathrm{R}'\mathrm{B}_0}
			:=
			\sum_{j=1}^{r^2}
			\Lambda^j_{\mathrm{R}'}\otimes\Lambda^j_{\mathrm{B}_0}.
		\end{equation*}
		Using the standard identities
		\begin{equation*}
			\sum_{i=1}^{r^2}
			\Lambda^i_{\mathrm{A}_0}\otimes(\Lambda^i_{\mathrm{R}})^T
			=
			r\ket{\Phi_r^+}\bra{\Phi_r^+}_{\mathrm{A}_0\mathrm{R}},
			\quad
			\sum_{j=1}^{r^2}
			\Lambda^j_{\mathrm{R}'}\otimes\Lambda^j_{\mathrm{B}_0}
			=
			W_{\mathrm{R}'\mathrm{B}_0},
		\end{equation*}
		where $W_{\mathrm{R}'\mathrm{B}_0}$ is the SWAP operator, we have
		\begin{equation*}
			P_{\mathrm{A}_0\mathrm{R}}
			=
			\ket{\Phi_r^+}\bra{\Phi_r^+}_{\mathrm{A}_0\mathrm{R}},
			\quad
			Q_{\mathrm{R}'\mathrm{B}_0}
			=
			W_{\mathrm{R}'\mathrm{B}_0},
		\end{equation*}
		and thus $\|P_{\mathrm{A}_0\mathrm{R}}\|=\|Q_{\mathrm{R}'\mathrm{B}_0}\|=1$.
		For $s,t=1,\ldots,m$, the target correlation $c_\mathrm q(s,t)$ becomes 
		\begin{align*} 
			c_\mathrm q(s,t) 
			&= 
			\Tr\big[ 
			(P_{\mathrm{A}_0\mathrm{R}}\otimes Q_{\mathrm{R}'\mathrm{B}_0}) 
			(\tau_{\mathrm{A}_0}^s 
			\otimes 
			\ket{\Phi^+_r}\bra{\Phi^+_r}_{\mathrm{R}\mathrm{R}'} 
			\otimes 
			\omega_{\mathrm{B}_0}^t) 
			\big]\\ 
			&= 
			\frac{1}{r^2}
			\sum_{i,j=1}^{r^2} 
			\Tr_{\mathrm{A}_0}[\Lambda_{\mathrm{A}_0}^i\tau_{\mathrm{A}_0}^s] 
			\Tr_{\mathrm{B}_0}[\Lambda_{\mathrm{B}_0}^j\omega_{\mathrm{B}_0}^t] 
			\Tr_{\mathrm{R}}[\Lambda_{\mathrm{R}}^i\Lambda_{\mathrm{R}}^j]\\ 
			&= 
			\frac{1}{r^2}
			\sum_{i=1}^{r^2} 
			\Tr_{\mathrm{A}_0}[\Lambda_{\mathrm{A}_0}^i\rho_{\mathrm{A}_0}^s] 
			\Tr_{\mathrm{B}_0}[\Lambda_{\mathrm{B}_0}^i\rho_{\mathrm{B}_0}^t]
			= 
			\frac{1}{r^2}\Tr[\rho^s\rho^t]. 
		\end{align*} 
		Hence the $m\times m$ submatrix of the correlation matrix corresponding to $s,t=1,\ldots,m$ is a positive scalar multiple 
		of the Gram matrix $\big(\Tr[\rho^s\rho^t]\big)_{s,t=1}^m$. 
		Since $\{\rho^k\}_{k=1}^m$ are linearly independent, this Gram 	matrix has rank $m$. 
		Therefore, the rank of the full $m\times n$ correlation matrix $\big(c_\mathrm q(s,t)\big)_{s,t}$ is $m$. 
		Now suppose a shared state $\widetilde{\rho}_{\mathrm{U}\mathrm{U}'}$ on $\C^u\otimes\C^u$ with $u<r$ and the correlation 
		$$ 
		\widetilde{c}_\mathrm q(s,t) 
		= 
		\Tr[ 
		(\widetilde{P}_{\mathrm{A}_0\mathrm{U}}\otimes\widetilde{Q}_{\mathrm{U}'\mathrm{B}_0}) 
		(\tau^s_{\mathrm{A}_0}\otimes\widetilde{\rho}_{\mathrm{U}\mathrm{U}'} 
		\otimes\omega^t_{\mathrm{B}_0}) 
		] 
		$$ 
		produced by arbitrary 
		$\widetilde{P}_{\mathrm{A}_0\mathrm{U}},~\widetilde{Q}_{\mathrm{U}'\mathrm{B}_0}$. 
		It can be rewritten as 
		$$ 
		\widetilde{c}_\mathrm q(s,t) 
		= 
		\Tr_{\mathrm{U}\mathrm{U}'} 
		\big[ 
		(E_{\mathrm{U}}^s\otimes F_{\mathrm{U}'}^t)\widetilde{\rho}_{\mathrm{U}\mathrm{U}'} 
		\big], 
		$$ 
		where 
		\begin{equation*} 
			E_{\mathrm{U}}^s 
			:= 
			\Tr_{\mathrm{A}_0}\big[ 
			\widetilde{P}_{\mathrm{A}_0\mathrm{U}} 
			(\tau_{\mathrm{A}_0}^s\otimes\1_{\mathrm{U}}) 
			\big], 
			\quad 
			F_{\mathrm{U}'}^t 
			:= 
			\Tr_{\mathrm{B}_0}\big[ 
			\widetilde{Q}_{\mathrm{U}'\mathrm{B}_0} 
			(\1_{\mathrm{U}'}\otimes\omega_{\mathrm{B}_0}^t) 
			\big] 
		\end{equation*} 
		are effective observables on $\C^u$. 
		To calculate the rank of the matrix $\{\widetilde{c}_\mathrm q(s,t)\}$, we take a CONS $\{G^k\}_{k=1}^{u^2}$ of $\LL_S(\C^u)$ with respect to the Hilbert-Schmidt inner product and expand 
		\begin{equation*} 
			E_{\mathrm{U}}^s 
			= 
			\sum_{\mu=1}^{u^2} 
			x^{s,\mu}G_{\mathrm{U}}^\mu, 
			\quad 
			F_{\mathrm{U}'}^t 
			= 
			\sum_{\nu=1}^{u^2} 
			y^{t,\nu}G_{\mathrm{U}'}^\nu. 
		\end{equation*} 
		It indicates 
		\begin{align*} 
			\widetilde{c}_\mathrm q(s,t) 
			= 
			\sum_{\mu,\nu=1}^{u^2} 
			x^{s,\mu} 
			\cdot 
			\Tr\big[ 
			(G_{\mathrm{U}}^\mu\otimes G_{\mathrm{U}'}^\nu) 
			\widetilde{\rho}_{\mathrm{U}\mathrm{U}'} 
			\big] 
			\cdot 
			y^{t,\nu}
			= 
			\big( 
			X\cdot\Gamma\cdot Y 
			\big)_{s,t}, 
		\end{align*} 
		where we defined a $m\times u^2$ matrix $X=(x^{s,\mu})_{s,\mu}$, 
		a $u^2\times u^2$ matrix 
		\begin{equation*} 
			\Gamma 
			= 
			\big( 
			\Tr[ 
			(G_{\mathrm{U}}^\mu\otimes G_{\mathrm{U}'}^\nu) 
			\widetilde{\rho}_{\mathrm{U}\mathrm{U}'} 
			] 
			\big)_{\mu,\nu}, 
		\end{equation*} 
		and a $u^2\times n$ matrix $Y=(y^{t,\nu})_{\nu,t}$. 
		Since multiplying matrices does not increase the rank, the correlation matrix $\big(\widetilde{c}_\mathrm q(s,t)\big)_{s,t}$ has rank at most $u^2<m$ (note that $u<r=\lceil\sqrt m\rceil$ implies $u<\sqrt m$).
		This contradicts the fact that the target correlation matrix has rank $m$. 
	\end{proof}
	
	%%%%%%%%%%%%%%%%%%%%
	\begin{rmk}[Refinement by input-span dimension]
		\label{rem:input-span-dimension}
		The proof above depends only on the real dimensions of the local input spans, rather than the cardinalities of the input families	(see \cref{eq:dim_span}).
		This gives the following refinement.
		Let
		\begin{equation*}
			k_{\mathrm{A}_0}
			:=
			\dim\operatorname{span}_{\R}
			\{\tau^s_{\mathrm{A}_0}\}_{s=1}^m,
			\quad
			k_{\mathrm{B}_0}
			:=
			\dim\operatorname{span}_{\R}
			\{\omega^t_{\mathrm{B}_0}\}_{t=1}^n,
		\end{equation*}
		and set
		\begin{equation*}
			r_{\rm span}
			:=
			\left\lceil
			\sqrt{\min\{k_{\mathrm{A}_0},k_{\mathrm{B}_0}\}}
			\right\rceil.
		\end{equation*}
		Assume without loss of generality that $k_{\mathrm{A}_0}\le k_{\mathrm{B}_0}$.
		Since $M_{\mathrm{A}}$ in \cref{eq:MN} is real-linear, the space $\mc V_{\mathrm{A}}$ in \cref{eq:dim_span} satisfies
		\begin{equation*}
			q\le\dim_{\R}\mc V_{\mathrm{A}}\le k_{\mathrm{A}_0}\le r_{\rm span}^2.
		\end{equation*}
		The proof of part (1) applies with $r$ replaced by $r_{\rm span}$.
		Thus the target correlation admits a maximally-entangled realization of local dimension $r_{\rm span}$ and
		\begin{equation*}
			\|\widetilde P\|\cdot\|\widetilde Q\|
			\le
			2r_{\rm span}^2.
		\end{equation*}
		Moreover, this dimension bound is also optimal.
		In fact, for any $k\le\min\{m,n\}$, set $r_k:=\lceil\sqrt{k}\rceil$ and choose $k$ linearly independent density matrices $\{\rho^s\}_{s=1}^k$ in $\state(\C^{r_k})$.
		The input families can be chosen as
		\begin{equation*}
			\tau^s_{\mathrm{A}_0}
			=
			\left\{
			\begin{aligned}
				&\rho^s_{\mathrm{A}_0}&&(s=1,\ldots,k),\\
				&\rho^1_{\mathrm{A}_0}&&(s>k),
			\end{aligned}
			\right.
			\qquad
			\omega^t_{\mathrm{B}_0}
			=
			\left\{
			\begin{aligned}
				&\rho^t_{\mathrm{B}_0}&&(t=1,\ldots,k),\\
				&\rho^1_{\mathrm{B}_0}&&(t>k)
			\end{aligned}
			\right.
		\end{equation*}
		so that $k_{\mathrm{A}_0}=k_{\mathrm{B}_0}=k$.
		Applying the construction and the rank argument of part (2) with $k$ in place of $m$, the resulting correlation matrix contains a $k\times k$ submatrix proportional to the Gram matrix $\big(\Tr[\rho^s\rho^t]\big)_{s,t=1}^k$ and hence has rank $k$.
		Therefore, no realization with local dimension	$u<\lceil\sqrt{k}\rceil$ is possible.
		This shows the optimality of the dimension	$r_{\rm span}=\lceil
		\sqrt{\min\{k_{\mathrm{A}_0},k_{\mathrm{B}_0}\}}\rceil$.
		We note that, as in the ordinary Tsirelson theorem, our aim here is to give a worst-case bound reproducing all q-input correlations with arbitrary input families, rather than an optimal bound for a fixed input family.
	\end{rmk}
	%%%%%%%%%%%%%%%%%%
	%%%%%%%%%%%%%%%%%%
	%%%%%%%%%%%%%%%%%%
	%%%%%%%%%%%%%%%%%%
	%%%%%%%%%%%%%%%%%%
	%%%%%%%%%%%%%%%%%%
	%%%%%%%%%%%%%%%%%%
	%%%%%%%%%%%%%%%%%%
	%%%%%%%%%%%%%%%%%%
	%%%%%%%%%%%%%%%%%%

	%%%%%%%%%%%%%%%%%%%%%
	%%%%%%%%%%%%%%%%%%%%%
	%%%%%%%%%%%%%%%%%%%%%
	%%%%%%%%%%%%%%%%%%%%%
	%%%%%%%%%%%%%%%%%%%%%
	%%%%%%%%%%%%%%%%%%%%%
	
	\section{Necessity of spectral amplification}
	\label{sec:spectral-amplification}
	
	\cref{thm:Bus-Tsirel} shows that every q-input correlation can be simulated using a finite-dimensional maximally entangled state when norm amplification of the simulating self-adjoint operators is allowed.
	We now ask whether it is possible to keep the operator norms at most one in the simulation as in Tsirelson's original theorem.
	In the following, we fix the numbers of quantum inputs $m,n\in\N$ and write
	\begin{equation*}
		k_{\mathrm{A}_0}:=\dim\operatorname{span}_{\R}\{\tau^s_{\mathrm{A}_0}\}_{s=1}^m,
		\quad
		k_{\mathrm{B}_0}:=\dim\operatorname{span}_{\R}\{\omega^t_{\mathrm{B}_0}\}_{t=1}^n
	\end{equation*}
	for the dimensions of the local input spans.

	%%%%%%
	%%%%%%
	\subsection{Quantum XOR games}
	\label{subsec:XOR}
	%%%%%%
	%%%%%%
	We start by recalling the quantum XOR game $T_N$ introduced in Ref.~\cite{6597757}.
	Fix an integer $N\ge 1$ and define
	\begin{equation*}
		\ket{v_N}
		:=
		\frac{1}{\sqrt N}\sum_{i=1}^N \ket{i}\otimes\ket{i}
	\end{equation*}
	on $\C^{N+1}\otimes\C^{N+1}$ and two orthogonal states
	\begin{equation*}
		\ket{\psi_\pm}
		:=
		\frac{1}{\sqrt2}
		\bigl(
		\ket{0}\otimes\ket{0}
		\pm
		\ket{v_N}
		\bigr),
	\end{equation*}
	where $\{\ket{i}\}_{i=0}^N$ is a CONS of $\C^{N+1}$.
	The game is played by two spatially separated players, Alice and Bob, and a referee.
	Before the game starts, Alice and Bob share a finite-dimensional bipartite state $\rho_{\mathrm{AB}}$ on $\hi_{\mathrm{A}}\otimes\hi_{\mathrm{B}}$.
	The referee chooses a sign $z\in\{+1,-1\}$ uniformly at random, prepares the corresponding state $\ket{\psi_z}$ on two systems $\mathrm{A_0}$ and $\mathrm{B_0}$, and sends $\mathrm{A_0}$ to Alice and $\mathrm{B_0}$ to Bob.
	After receiving the referee's systems, Alice performs a binary measurement on her joint system $\mathrm{A_0A}$, while Bob performs a binary measurement on $\mathrm{BB_0}$.
	They obtain outcomes $a,b\in\{+1,-1\}$, respectively, and output these values to the referee without communicating with each other.
	The players win if their outputs satisfy $ab=z$.
	These steps define the quantum XOR game $T_N$.
	Unlike the q-input scenario considered in \cref{sec:BNL}, the states $\ket{\psi_\pm}$ are entangled across $\mathrm{A}_0\mathrm{B}_0$.
	We will relate this game to q-input correlations in the next subsection.

	It is convenient to represent each binary measurement by a self-adjoint operator.
	For a binary POVM $\{M_+,M_-\}$, we associate the self-adjoint operator
	\begin{equation*}
		P:=M_+-M_-,\quad -\1\le P\le\1.
	\end{equation*}
	Conversely, every self-adjoint operator $P$ satisfying $-\1\le P\le\1$ defines a binary POVM $\{M_+,M_-\}$ through
	\begin{equation*}
		M_\pm=\frac{\1\pm P}{2}.
	\end{equation*}
	We thus represent Alice's and Bob's measurements by self-adjoint operators $P_{\mathrm{A}_0\mathrm{A}},Q_{\mathrm{B}\mathrm{B}_0}$ with $\|P_{\mathrm{A}_0\mathrm{A}}\|,\|Q_{\mathrm{B}\mathrm{B}_0}\|\le1$, respectively.
	A strategy for $T_N$ is then specified by $(\rho_{\mathrm{AB}},P_{\mathrm{A}_0\mathrm{A}},Q_{\mathrm{B}\mathrm{B}_0})$.
	Since the smaller of the two local Hilbert spaces can be isometrically embedded into the larger one, we can, without loss of generality, take $\hi_{\mathrm{A}}\simeq\hi_{\mathrm{B}}\simeq\C^d$
	and refer to $d\in\N$ as the local dimension of the strategy.
	For a strategy $(\rho_{\mathrm{AB}},P_{\mathrm{A}_0\mathrm{A}},Q_{\mathrm{B}\mathrm{B}_0})$, we define its bias as
	\begin{equation*}
		\beta_N(\rho_{\mathrm{AB}},P_{\mathrm{A}_0\mathrm{A}},Q_{\mathrm{B}\mathrm{B}_0})
		:=
		\Pr[\mathrm{win}]
		-
		\Pr[\mathrm{lose}]
		=
		2\Pr[\mathrm{win}]-1.
	\end{equation*}
	For simplicity, we write $\beta_N(\rho,P,Q)$ when the underlying systems are clear.
	A direct calculation gives
	\begin{equation}
		\label{eq:beta}
		\beta_N(\rho,P,Q)
		=
		\Tr\Big[
		(P_{\mathrm{A}_0\mathrm{A}}\otimes Q_{\mathrm{B}\mathrm{B}_0})
		\bigl(
		(M_N)_{\mathrm{A}_0\mathrm{B}_0}\otimes\rho_{\mathrm{AB}}
		\bigr)
		\Big],
	\end{equation}
	where
	\begin{align*}
		M_N
		&:=
		\frac12
		\left(
		\ketbra{\psi_+}{\psi_+}
		-
		\ketbra{\psi_-}{\psi_-}
		\right)
		=
		\frac{1}{2\sqrt N}
		\sum_{i=1}^{N}
		\bigl(
		\ketbra{00}{ii}
		+
		\ketbra{ii}{00}
		\bigr).
	\end{align*}
	In \cref{eq:beta}, the tensor factors are understood to be ordered as $\mathrm{A}_0\mathrm{A}\mathrm{B}\mathrm{B}_0$.
	For each local dimension $d\in\N$, let
	\begin{equation*}
		\omega_d^*(T_N)
		:=
		\sup_{\rho,P,Q}
		\beta_N(\rho,P,Q),
	\end{equation*}
	where the supremum is taken over all strategies with $\hi_{\mathrm{A}}\simeq\hi_{\mathrm{B}}\simeq\C^d$.
	The optimal bias over arbitrary finite-dimensional strategies is then defined by
	\begin{equation*}
		\omega^*(T_N)
		:=
		\sup_{d\in\N}~\omega_d^*(T_N).
	\end{equation*}
	We also need the optimal bias when the players share a maximally entangled state.
	For $\ket{\Phi_d^+}:=\frac{1}{\sqrt d}\sum_{j=1}^d\ket{j}\otimes\ket{j}$, define
	\begin{equation*}
		\omega_d^{\rm ME}(T_N)
		:=
		\sup_{P,Q}
		\beta_N(
		\ketbra{\Phi_d^+}{\Phi_d^+},
		P,Q
		),
	\end{equation*}
	where the supremum is over self-adjoint operators $P_{\mathrm{A}_0\mathrm{A}},Q_{\mathrm{B}\mathrm{B}_0}$ with $\hi_{\mathrm{A}}\simeq\hi_{\mathrm{B}}\simeq\C^d$ and $\|P_{\mathrm{A}_0\mathrm{A}}\|,\|Q_{\mathrm{B}\mathrm{B}_0}\|\le1$.
	We then define
	\begin{equation*}
		\omega^{\rm ME}(T_N)
		:=
		\sup_{d\in\N}~
		\omega_d^{\rm ME}(T_N).
	\end{equation*}
	It was proved in Ref.~\cite{6597757} that
	\begin{equation}
		\omega^*(T_N)=1,
		\quad
		\omega^{\rm ME}(T_N)=\frac{1}{\sqrt N}.
		\label{eq:TN-biases}
	\end{equation}
	For $N\ge2$, however,
	\begin{equation*}
		\omega_d^*(T_N)<1
		\quad
		\forall d\in\N,
	\end{equation*}
	and thus the value $\omega^*(T_N)=1$ is not attained at any finite local dimension.
	Nevertheless, for every $\varepsilon>0$, there exists a finite-dimensional strategy $(\rho_{\mathrm{AB}},P_{\mathrm{A}_0\mathrm{A}},Q_{\mathrm{B}\mathrm{B}_0})$ such that
	\begin{equation}
		\beta_N(\rho,P,Q)\ge 1-\varepsilon.
		\label{eq:TN-biases2}
	\end{equation}
	In contrast, if Alice and Bob are restricted to sharing a finite-dimensional maximally entangled state, then every strategy satisfies
	\begin{equation*}
		\beta_N\le \frac{1}{\sqrt N}.
	\end{equation*}
	Hence, as $N$ grows, the game $T_N$ separates general strategies from those using maximally entangled states in terms of the achievable bias.

	%%%%%%%%%%%%%%%%
	%%%%%%%%%%%%%%%%
	\subsection{Rephrasing $T_N$ as a q-input Bell scenario}
	\label{subsec:XOR2}
	
	We continue using the notation introduced in the previous subsection.
	Our aim here is to express the bias \cref{eq:beta} as a linear functional of q-input correlations.
	Let
	\begin{equation*}
		X^i:=\ketbra{0}{i}+\ketbra{i}{0},
		\quad
		Y^i:=-\mathrm{i}
		\bigl(\ketbra{0}{i}-\ketbra{i}{0}\bigr),
		\qquad i=1,\ldots,N.
	\end{equation*}
	These are self-adjoint operators on $\C^{N+1}$ and satisfy
	\begin{equation*}
		X^i\otimes X^i-Y^i\otimes Y^i
		=
		2\bigl(
		\ketbra{00}{ii}
		+
		\ketbra{ii}{00}
		\bigr).
	\end{equation*}
	Hence
	\begin{equation*}
		M_N
		=
		\frac{1}{4\sqrt N}
		\sum_{i=1}^N
		\left(
		X_{\mathrm{A}_0}^i\otimes X_{\mathrm{B}_0}^i
		-Y_{\mathrm{A}_0}^i\otimes Y_{\mathrm{B}_0}^i
		\right).
	\end{equation*}
	To express this in terms of product quantum inputs, we define an index set
	\begin{equation*}
		\Lambda_N
		:=
		\{0\}\cup\bigl(\{1,\ldots,N\}\times\{X,Y\}\bigr),
	\end{equation*}
	so that $|\Lambda_N|=2N+1$.
	We then introduce the q-input families $\{\tau_{\mathrm{A}_0}^{s}\}_{s\in\Lambda_N},\{\omega_{\mathrm{B}_0}^{t}\}_{t\in\Lambda_N}$ by
	\begin{equation}
		\label{eq:TN-inputs}
		\begin{aligned}
			\tau_{\mathrm{A}_0}^{0}
			&:=
			\frac{\1_{\mathrm{A}_0}}{N+1},
			&
			\tau_{\mathrm{A}_0}^{(i,X)}
			&:=
			\frac{\1_{\mathrm{A}_0}+X_{\mathrm{A}_0}^i}{N+1},
			&
			\tau_{\mathrm{A}_0}^{(i,Y)}
			&:=
			\frac{\1_{\mathrm{A}_0}+Y_{\mathrm{A}_0}^i}{N+1},
			\\
			\omega_{\mathrm{B}_0}^{0}
			&:=
			\frac{\1_{\mathrm{B}_0}}{N+1},
			&
			\omega_{\mathrm{B}_0}^{(i,X)}
			&:=
			\frac{\1_{\mathrm{B}_0}+X_{\mathrm{B}_0}^i}{N+1},
			&
			\omega_{\mathrm{B}_0}^{(i,Y)}
			&:=
			\frac{\1_{\mathrm{B}_0}+Y_{\mathrm{B}_0}^i}{N+1}
		\end{aligned}
		\qquad (i=1,\ldots,N).
	\end{equation}
	Since $\1,X^1,Y^1,\ldots,X^N,Y^N$ are linearly independent, these input families satisfy
	\begin{equation*}
		k_{\mathrm{A}_0}=k_{\mathrm{B}_0}=2N+1.
	\end{equation*}
	
	We now consider the q-input correlations generated by these input families.
	Let $\rho_{\mathrm{AB}}$ be a finite-dimensional bipartite state shared by Alice and Bob, and let $P_{\mathrm{A}_0\mathrm{A}},Q_{\mathrm{B}\mathrm{B}_0}$ with $\|P_{\mathrm{A}_0\mathrm{A}}\|,\|Q_{\mathrm{B}\mathrm{B}_0}\|\le1$ be the self-adjoint operators representing their binary measurements.
	For the strategy $(\rho_{\mathrm{AB}},P_{\mathrm{A}_0\mathrm{A}},Q_{\mathrm{B}\mathrm{B}_0})$, the corresponding q-input correlation is
	\begin{equation}
		c_{\mathrm{q}}^{[\rho,P,Q]}(s,t)
		:=
		\Tr\Big[
		(P_{\mathrm{A}_0\mathrm{A}}\otimes Q_{\mathrm{B}\mathrm{B}_0})
		\bigl(
		\tau_{\mathrm{A}_0}^{s}\otimes\rho_{\mathrm{AB}}\otimes\omega_{\mathrm{B}_0}^{t}
		\bigr)
		\Big],
		\quad
		s,t\in\Lambda_N.
		\label{eq:TN-Buscemi-correlation}
	\end{equation}
	For simplicity, we write $c_{\mathrm{q}}(s,t)$ whenever the underlying strategy is clear.
	For such a correlation $c_{\mathrm q}$, we define a linear functional
	\begin{equation*}
		\mathcal B_N(c_{\mathrm{q}})
		:=
		\frac{(N+1)^2}{4\sqrt N}
		\sum_{i=1}^{N}
		\Big(
		[c_{\mathrm{q}}((i,X),(i,X))
		-c_{\mathrm{q}}((i,X),0)
		-c_{\mathrm{q}}(0,(i,X))]
		-
		[c_{\mathrm{q}}((i,Y),(i,Y))
		-c_{\mathrm{q}}((i,Y),0)
		-c_{\mathrm{q}}(0,(i,Y))]
		\Big).
	\end{equation*}
	Since
	\[
	\begin{alignedat}{2}
		X_{\mathrm{A}_0}^i
		&=
		(N+1)(\tau_{\mathrm{A}_0}^{(i,X)}-\tau_{\mathrm{A}_0}^{0}),
		\quad&
		X_{\mathrm{B}_0}^i
		&=
		(N+1)(\omega_{\mathrm{B}_0}^{(i,X)}-\omega_{\mathrm{B}_0}^{0}),\\
		Y_{\mathrm{A}_0}^i
		&=
		(N+1)(\tau_{\mathrm{A}_0}^{(i,Y)}-\tau_{\mathrm{A}_0}^{0}),
		&
		Y_{\mathrm{B}_0}^i
		&=
		(N+1)(\omega_{\mathrm{B}_0}^{(i,Y)}-\omega_{\mathrm{B}_0}^{0}),
	\end{alignedat}
	\]
	we have
	\begin{align}
		M_N
		=
		\frac{(N+1)^2}{4\sqrt N}
		\sum_{i=1}^{N}
		\Big[
		\bigl(
		\tau_{\mathrm{A}_0}^{(i,X)}-\tau_{\mathrm{A}_0}^{0}
		\bigr)
		\otimes
		\bigl(
		\omega_{\mathrm{B}_0}^{(i,X)}-\omega_{\mathrm{B}_0}^{0}
		\bigr)
		-
		\bigl(
		\tau_{\mathrm{A}_0}^{(i,Y)}-\tau_{\mathrm{A}_0}^{0}
		\bigr)
		\otimes
		\bigl(
		\omega_{\mathrm{B}_0}^{(i,Y)}-\omega_{\mathrm{B}_0}^{0}
		\bigr)
		\Big].
		\label{eq:TN-product-input-expansion}
	\end{align}
	Combining \cref{eq:TN-Buscemi-correlation,eq:TN-product-input-expansion}, we find that, for every strategy $(\rho_{\mathrm{AB}},P_{\mathrm{A}_0\mathrm{A}},Q_{\mathrm{B}\mathrm{B}_0})$, the associated q-input correlation $c_{\mathrm{q}}=c_{\mathrm{q}}^{[\rho,P,Q]}$ satisfies
	\begin{equation}
		\mathcal B_N(c_{\mathrm{q}}^{[\rho,P,Q]})
		=
		\Tr\Big[
		(P_{\mathrm{A}_0\mathrm{A}}\otimes Q_{\mathrm{B}\mathrm{B}_0})
		\bigl(
		(M_N)_{\mathrm{A}_0\mathrm{B}_0}\otimes\rho_{\mathrm{AB}}
		\bigr)
		\Big]
		=
		\beta_N(\rho,P,Q).
		\label{eq:BN-equals-XOR-bias}
	\end{equation}
	In other words, for the input states defined above, the functional $\mathcal B_N$ evaluates the bias of the quantum XOR game $T_N$.
	Now fix $\varepsilon\in(0,1)$.
	By \cref{eq:TN-biases,eq:TN-biases2}, there exists a finite-dimensional strategy $(\rho_{\mathrm{AB}},P_{\mathrm{A}_0\mathrm{A}},Q_{\mathrm{B}\mathrm{B}_0})$ with $\|P_{\mathrm{A}_0\mathrm{A}}\|,\|Q_{\mathrm{B}\mathrm{B}_0}\|\le1$ such that $\beta_N(\rho,P,Q)\ge 1-\varepsilon$.
	We denote by $c_{\mathrm{q,RV}}^{\varepsilon}$ the q-input correlation generated from the input families \cref{eq:TN-inputs} and such a strategy.
	Then \cref{eq:BN-equals-XOR-bias} implies
	\begin{equation*}
		\mathcal B_N(c_{\mathrm{q,RV}}^{\varepsilon})
		\ge
		1-\varepsilon.
	\end{equation*}
	The above construction is based on the quantum XOR game $T_N$ introduced by Regev and Vidick~\cite{6597757}.
	We often refer to $c_{\mathrm{q,RV}}^{\varepsilon}$ as a Regev-Vidick q-input correlation.

	%%%%%%%%%%%
	%%%%%%%%%%%
	\subsection{Norm amplification is necessary}
	%%%%%%%%%%%
	%%%%%%%%%%%
	\label{subsec:necessary_amplification}
	We now show that the Regev-Vidick q-input correlations introduced above yield a lower bound on the spectral cost of any simulation using a maximally entangled state.
	
	Fix $N\ge1$ and $\varepsilon\in(0,1)$, and consider a Regev-Vidick q-input correlation $c_{\mathrm{q,RV}}^{\varepsilon}$, which satisfies
	\begin{equation}
		\mathcal B_N(c_{\mathrm{q,RV}}^{\varepsilon})
		\ge 1-\varepsilon.
		\label{eq:RV-core-lower}
	\end{equation}
	Suppose that $c_{\mathrm{q,RV}}^{\varepsilon}$ is reproduced exactly using a maximally entangled state $\ket{\Phi_d^+}_{\mathrm{R}\mathrm{R}'}$ and self-adjoint operators $\widetilde P_{\mathrm{A}_0\mathrm{R}}$ and $\widetilde Q_{\mathrm{R}'\mathrm{B}_0}$, namely,
	\begin{equation*}
		c_{\mathrm{q,RV}}^{\varepsilon}(s,t)
		=
		\Tr\Big[
		(\widetilde P_{\mathrm{A}_0\mathrm{R}}\otimes\widetilde Q_{\mathrm{R}'\mathrm{B}_0})
		\bigl(
		\tau_{\mathrm{A}_0}^{s}
		\otimes
		\ketbra{\Phi_d^+}{\Phi_d^+}_{\mathrm{R}\mathrm{R}'}
		\otimes
		\omega_{\mathrm{B}_0}^{t}
		\bigr)
		\Big]
	\end{equation*}
	for every $s,t\in\Lambda_N$.
	By normalizing $\widetilde P$ and $\widetilde Q$, we can apply \cref{eq:TN-biases} to obtain
	\begin{align*}
		\mathcal B_N(c_{\mathrm{q,RV}}^{\varepsilon})
		&=
		\|\widetilde P\|\cdot\|\widetilde Q\|\cdot
			\beta_N\left(
			\ketbra{\Phi_d^+}{\Phi_d^+},
			\frac{\widetilde P}{\|\widetilde P\|},
			\frac{\widetilde Q}{\|\widetilde Q\|}
			\right)
		\\
		&\le
		\|\widetilde P\|\cdot\|\widetilde Q\|\cdot\omega^{\rm ME}(T_N)
		=
		\frac{\|\widetilde P\|\cdot\|\widetilde Q\|}{\sqrt N}.
	\end{align*}
	Then \cref{eq:RV-core-lower} implies
	\begin{equation}
		\|\widetilde P_{\mathrm{A}_0\mathrm{R}}\|\cdot\|\widetilde Q_{\mathrm{R}'\mathrm{B}_0}\|
		\ge
		(1-\varepsilon)\sqrt N.
		\label{eq:RV-core-norm-lower}
	\end{equation}
	That is, the Regev-Vidick q-input correlation provides a lower bound on the spectral cost of the simulation.
	It implies that norm amplification is necessary whenever $(1-\varepsilon)\sqrt N>1$.
	Note that the $2N+1$ inputs defining $c_{\mathrm{q,RV}}^{\varepsilon}$ can be embedded into larger input families simply by appending additional inputs.
	This yields the following statement for arbitrary input numbers.

	\begin{thm}[Norm amplification for arbitrary input numbers]
		\label{thm:spectral-amplification-necessary}
		Let $m,n\in\N$ and $\varepsilon\in(0,1)$.
		There exist $m$ quantum inputs for Alice, $n$ quantum inputs for Bob, and a finite-dimensional target strategy $(\rho_{\mathrm{AB}},P_{\mathrm{A}_0\mathrm{A}},Q_{\mathrm{B}\mathrm{B}_0})$ with $\|P_{\mathrm{A}_0\mathrm{A}}\|\le1,\|Q_{\mathrm{B}\mathrm{B}_0}\|\le1$ that generates a q-input correlation $c_\mathrm{q}^{m,n,\varepsilon}$ with the following property;
		every simulation of $c_\mathrm{q}^{m,n,\varepsilon}$ using a maximally entangled state of arbitrary finite local dimension and self-adjoint operators $\widetilde P_{\mathrm{A}_0\mathrm{R}}, \widetilde Q_{\mathrm{R}'\mathrm{B}_0}$ satisfies
		\begin{equation}
			\|\widetilde P_{\mathrm{A}_0\mathrm{R}}\|\cdot\|\widetilde Q_{\mathrm{R}'\mathrm{B}_0}\|
			\ge
			(1-\varepsilon)
			\sqrt{
				\left\lfloor
				\frac{\min\{m,n\}-1}{2}
				\right\rfloor
			}.
			\label{eq:one-sided-spectral-lower}
		\end{equation}
		For $\min\{m,n\}\ge 3$, the correlation $c_\mathrm{q}^{m,n,\varepsilon}$ can be chosen as the Regev-Vidick q-input correlation $c_{\mathrm{q,RV}}^{\varepsilon}$ (appending additional quantum inputs if necessary) with
		\[
		N=
		\left\lfloor
		\frac{\min\{m,n\}-1}{2}
		\right\rfloor .
		\]
	\end{thm}
	%%%%%%%%%
%	\begin{rmk}[The cases of $\min\{m,n\}=1,2$]
%		\label{rmk:one-two-inputs}
%		When $\min\{m,n\}=1,2$, the lower bound in \cref{eq:one-sided-spectral-lower} reduces to $\|\widetilde P_{\mathrm{A}_0\mathrm{R}}\|\cdot\|\widetilde Q_{\mathrm{R}'\mathrm{B}_0}\|\ge0$, and thus Theorem~\ref{thm:spectral-amplification-necessary} is trivially satisfied.
%	\end{rmk}
	%%%%%%%%%
	\begin{rmk}[Formulation in terms of the input-span dimension]
		\label{rem:input-span-amplification}
		As in Remark~\ref{rem:input-span-dimension}, the input-span dimension provides a more intrinsic parameter than the cardinality of the input family.
		Theorem~\ref{thm:spectral-amplification-necessary} admits the following formulation.
		For every integer $k=1,\ldots,\min\{m,n\}$ and every $\varepsilon\in(0,1)$, there exist input families of cardinalities $m$ and $n$ whose linear-span dimensions satisfy $k_{\mathrm{A}_0}=k_{\mathrm{B}_0}=k$ and a finite-dimensional target strategy such that any simulation of the resulting q-input correlation by a maximally entangled state satisfies
		\[
		\|\widetilde P_{\mathrm{A}_0\mathrm{R}}\|\cdot\|\widetilde Q_{\mathrm{R}'\mathrm{B}_0}\|
		\ge
		(1-\varepsilon)
		\sqrt{
			\left\lfloor\frac{k-1}{2}\right\rfloor
		}.
		\]
		In fact, the Regev-Vidick input families in \cref{eq:TN-inputs} have linear-span dimensions
		\[
		k_{\mathrm{A}_0}=k_{\mathrm{B}_0}=2N+1.
		\]
		Hence, for odd $k=2N+1$, the assertion follows directly from the construction used in Theorem~\ref{thm:spectral-amplification-necessary}.
		For even $k=2N+2$, we can append to each Regev-Vidick input family one density operator linearly independent of its real span (for example, $\ketbra{0}{0}$ is linearly independent of $\1,X^1,Y^1,\ldots,X^N,Y^N$).
		This increases both input-span dimensions by one without affecting the Regev-Vidick subcorrelation to which the theorem applies.
	\end{rmk}
	%%%%%%%%%
	\begin{proof}[Proof of \cref{thm:spectral-amplification-necessary}]
		Without loss of generality, let $m\le n$.
		Suppose $m\ge3$ and set
		\begin{equation*}
			N:=\left\lfloor\frac{m-1}{2}\right\rfloor.
		\end{equation*}
		Since $N\ge1$ and $2N+1\le m$, the $2N+1$ input states constituting the correlation $c_{\mathrm{q,RV}}^{\varepsilon}$ can be extended to input families of cardinalities $m$ and $n$ by appending arbitrary states (for example, repetitions of $\tau_{\mathrm{A}_0}^{0}$ and $\omega_{\mathrm{B}_0}^{0}$ are sufficient).
		Let $c_\mathrm{q}^{m,n,\varepsilon}$ denote the resulting correlation.
		Any maximally-entangled realization of $c_\mathrm{q}^{m,n,\varepsilon}$ also reproduces the original correlation $c_{\mathrm{q,RV}}^{\varepsilon}$ on $\Lambda_N\times\Lambda_N$.
		Hence \cref{eq:RV-core-norm-lower} applies and
		\begin{align*}
			\|\widetilde P_{\mathrm{A}_0\mathrm{R}}\|\cdot\|\widetilde Q_{\mathrm{R}'\mathrm{B}_0}\|
			&\ge
			(1-\varepsilon)\sqrt N
			=
			(1-\varepsilon)
			\sqrt{
				\left\lfloor
				\frac{m-1}{2}
				\right\rfloor
			}
		\end{align*}
		holds, which proves \cref{eq:one-sided-spectral-lower}.
		It remains to consider $m=1,2$.
		In these cases the right-hand side of \cref{eq:one-sided-spectral-lower} is zero, and thus the claim is trivial.
	\end{proof}
	%%%%%%%%%%%%

	%%%%%%%%%%%
	%%%%%%%%%%%
	\subsection{The cases $\min\{m,n\}\leq4$}
	\label{subsec:small-input-amplification}
	
	The lower bound obtained in \cref{subsec:necessary_amplification} does not imply norm amplification when $\min\{m,n\}\leq4$.
	In fact, for $\min\{m,n\}=3,4$, \cref{eq:one-sided-spectral-lower} only gives
	\[
	\|\widetilde P_{\mathrm{A}_0\mathrm{R}}\|\,\|\widetilde Q_{\mathrm{R}'\mathrm{B}_0}\|\geq1-\varepsilon,
	\]
	while for $\min\{m,n\}=1,2$ its right-hand side vanishes.
	We now consider these remaining cases.
	We show that norm amplification can always be avoided when $\min\{m,n\}=1$, whereas it is necessary when there are two or more quantum inputs on each side.

	We first consider $\min\{m,n\}=1$ and assume without loss of generality that $m=1$.
	Fix arbitrary input families $\{\tau^1_{\mathrm{A}_0}\},\{\omega^t_{\mathrm{B}_0}\}_{t=1}^n$ and a target strategy $(\rho_{\mathrm{AB}},P_{\mathrm{A}_0\mathrm{A}},Q_{\mathrm{B}\mathrm{B}_0})$ with $\|P_{\mathrm{A}_0\mathrm{A}}\|,\|Q_{\mathrm{B}\mathrm{B}_0}\|\leq1$.
	There exists a self-adjoint operator $H_{\mathrm{B}_0}\in\LL_S(\hi_{\mathrm{B}_0})$ such that
	\[
	\Tr[H_{\mathrm{B}_0}\sigma_{\mathrm{B}_0}]
	=
	\Tr\left[
	(P_{\mathrm{A}_0\mathrm{A}}\otimes Q_{\mathrm{B}\mathrm{B}_0})
	(\tau^1_{\mathrm{A}_0}\otimes\rho_{\mathrm{AB}}\otimes\sigma_{\mathrm{B}_0})
	\right]
	\]
	for every $\sigma_{\mathrm{B}_0}\in\state(\hi_{\mathrm{B}_0})$.
	Since $\|P_{\mathrm{A}_0\mathrm{A}}\otimes Q_{\mathrm{B}\mathrm{B}_0}\|\leq1$, we have $|\Tr[H_{\mathrm{B}_0}\sigma_{\mathrm{B}_0}]|\leq1$ for every $\sigma_{\mathrm{B}_0}$, which implies $\|H_{\mathrm{B}_0}\|\leq1$.
	We take $\hi_{\mathrm{R}}\simeq\hi_{\mathrm{R}'}\simeq\C$ and set
	\[
	\widetilde P_{\mathrm{A}_0\mathrm{R}}:=\1_{\mathrm{A}_0},
	\quad
	\widetilde Q_{\mathrm{R}'\mathrm{B}_0}:=H_{\mathrm{B}_0}.
	\]
	These operators reproduce $c_q(1,t)=\Tr[H_{\mathrm{B}_0}\omega^t_{\mathrm{B}_0}]$ for every $t$ without amplifying the norms.

	Let us next consider $\min\{m,n\}=2$ and assume without loss of generality that $m=2$.
	We mainly treat $n=2$; the case $n>2$ follows by appending additional quantum inputs to Bob's family.
	We give an explicit construction of a q-input correlation for which norm amplification is necessary.
	Let $\hi_{\mathrm{A}_0}\simeq\hi_{\mathrm{B}_0}\simeq\C^2$ and take
	\begin{equation}
		\tau^s_{\mathrm{A}_0}=\omega^s_{\mathrm{B}_0}:=\ketbra{\phi_s}{\phi_s},
		\quad
		|\phi_s\rangle
		:=\frac{(\sqrt3+\sqrt2)|0\rangle+s(\sqrt3-\sqrt2)|1\rangle}{\sqrt{10}}
		\quad(s\in\{+1,-1\})
		\label{eq:2input}
	\end{equation}
	as input states.
	These q-input families span real linear spaces whose dimensions are $k_{\mathrm{A}_0}=k_{\mathrm{B}_0}=2$.
	For a q-input correlation $c_{\mathrm{q}}\equiv\{c_{\mathrm{q}}(s,t)\}_{s,t=\pm1}$ generated by these inputs, we define
	\begin{equation}
		\mathcal D(c_{\mathrm{q}})
		:=
		\frac14\sum_{s,t=\pm1}c_{\mathrm{q}}(s,t)
		+\frac{25}{4}\sum_{s,t=\pm1}st\,c_{\mathrm{q}}(s,t).
		\label{eq:two-input-functional}
	\end{equation}
	Suppose now that $c_{\mathrm{q}}$ is simulated by the maximally entangled state $|\Phi_d^+\rangle_{\mathrm{R}\mathrm{R}'}$ and self-adjoint operators $\widetilde P_{\mathrm{A}_0\mathrm{R}},\widetilde Q_{\mathrm{R}'\mathrm{B}_0}$.
	We write
	\[
	\widetilde P_{\mathrm{A}_0\mathrm{R}}
	=\sum_{i,j=0}^1|i\rangle\langle j|_{\mathrm{A}_0}\otimes E_{\mathrm R}^{ij},
	\quad
	\widetilde Q_{\mathrm{R}'\mathrm{B}_0}
	=\sum_{i,j=0}^1 F_{\mathrm R'}^{ij}\otimes|i\rangle\langle j|_{\mathrm{B}_0},
	\]
	and define
	\[
	\begin{aligned}
		M_{\mathrm R}^{0}&:=aE_{\mathrm R}^{00}+bE_{\mathrm R}^{11}, \quad&
		M_{\mathrm R}^{1}&:=\frac{E_{\mathrm R}^{01}+E_{\mathrm R}^{10}}{2},\\
		N_{\mathrm R'}^{0}&:=aF_{\mathrm R'}^{00}+bF_{\mathrm R'}^{11}, &
		N_{\mathrm R'}^{1}&:=\frac{F_{\mathrm R'}^{01}+F_{\mathrm R'}^{10}}{2},
	\end{aligned}
	\]
	where
	\[
	a:=\frac{5+2\sqrt6}{10},
	\quad
	b:=1-a=\frac{5-2\sqrt6}{10}.
	\]
	Since the input states in \cref{eq:2input} have the matrix representation
	\[
	\tau^s_{\mathrm{A}_0}
	=\omega^s_{\mathrm{B}_0}
	=
	\begin{pmatrix}
		a & s/10\\
		s/10 & b
	\end{pmatrix},
	\]
	the corresponding effective operators are
	\[
	\begin{aligned}
		\Tr_{\mathrm{A}_0}\left[
		\widetilde P_{\mathrm{A}_0\mathrm{R}}
		(\tau^s_{\mathrm{A}_0}\otimes\1_{\mathrm R})
		\right]
		=M_{\mathrm R}^{0}+\frac{s}{5}M_{\mathrm R}^{1},
		\quad
		\Tr_{\mathrm{B}_0}\left[
		\widetilde Q_{\mathrm{R}'\mathrm{B}_0}
		(\1_{\mathrm R'}\otimes\omega^t_{\mathrm{B}_0})
		\right]
		=N_{\mathrm R'}^{0}+\frac{t}{5}N_{\mathrm R'}^{1}.
	\end{aligned}
	\]
	By means of \cref{eq:ME_transpose}, the correlation is expressed as
	\[
	c_{\mathrm q}(s,t)
	=\frac1d\Tr\left[
	\left(M_{\mathrm R}^{0}+\frac{s}{5}M_{\mathrm R}^{1}\right)^T
	\left(N_{\mathrm R'}^{0}+\frac{t}{5}N_{\mathrm R'}^{1}\right)
	\right].
	\]
	Substituting this into \cref{eq:two-input-functional}, we obtain
	\begin{equation}
		\mathcal D(c_{\mathrm q})
		=\frac1d\Tr[(M_{\mathrm R}^{0})^TN_{\mathrm R'}^{0}+(M_{\mathrm R}^{1})^TN_{\mathrm R'}^{1}].
		\label{eq:two-input-ME}
	\end{equation}
	Let us next bound the Hilbert-Schmidt norms of the operators $M_{\mathrm R}^{0},M_{\mathrm R}^{1}$.
	Since $\widetilde P_{\mathrm{A}_0\mathrm{R}}$ is self-adjoint, we have $E_{\mathrm R}^{ij}=(E_{\mathrm R}^{ji})^\dagger~(i,j=0,1)$.
	Thus
	\begin{align}
		\sum_{i=0,1}\|M_{\mathrm R}^{i}\|_{\rm HS}^2
		&\leq
		a\Tr[(E_{\mathrm R}^{00})^2]
		+b\Tr[(E_{\mathrm R}^{11})^2]
		+\Tr[E_{\mathrm R}^{01}E_{\mathrm R}^{10}]\notag\\
		&=
		\Tr_{\mathrm{R}}\left[
		a\,{}_{\mathrm{A}_0\!}\langle0|
		\widetilde P_{\mathrm{A}_0\mathrm{R}}^{\,2}|0\rangle_{\mathrm{A}_0}
		+b\,{}_{\mathrm{A}_0\!}\langle1|
		\widetilde P_{\mathrm{A}_0\mathrm{R}}^{\,2}|1\rangle_{\mathrm{A}_0}
		\right]\notag\\
		&\leq d\|\widetilde P_{\mathrm{A}_0\mathrm{R}}\|^2,
		\label{eq:HS}
	\end{align}
	where $\|\cdot\|_{\rm HS}$ denotes the Hilbert-Schmidt norm.
	The last inequality follows from $\widetilde P_{\mathrm{A}_0\mathrm{R}}^{2}
	\leq\|\widetilde P_{\mathrm{A}_0\mathrm{R}}\|^2\1_{\mathrm{A}_0\mathrm{R}}$.
	Applying the same argument to $\widetilde Q_{\mathrm{R}'\mathrm{B}_0}$ gives
	\[
	\sum_{i=0,1}\|N_{\mathrm R'}^{i}\|_{\rm HS}^2
	\leq d\|\widetilde Q_{\mathrm{R}'\mathrm{B}_0}\|^2.
	\]
	Hence, by \cref{eq:two-input-ME} and the Cauchy-Schwarz inequality, every maximally entangled realization satisfies
	\begin{align}
		|\mathcal D(c_{\mathrm{q}})|
		\leq\frac1d
		\left(\sum_{i=0,1}\|M_{\mathrm R}^{i}\|_{\rm HS}^2\right)^{\!\frac{1}{2}}
		\left(\sum_{i=0,1}\|N_{\mathrm R'}^{i}\|_{\rm HS}^2\right)^{\!\frac{1}{2}}
		\leq\|\widetilde P_{\mathrm{A}_0\mathrm{R}}\|\cdot\|\widetilde Q_{\mathrm{R}'\mathrm{B}_0}\|.
		\label{eq:two-input-ME-bound}
	\end{align}
	We now construct a target strategy.
	Let $\hi_{\mathrm{A}}\simeq\hi_{\mathrm{B}}\simeq\C^2$ and take
	\[
	|\psi\rangle_{\mathrm{AB}}
	:=\frac{(2\sqrt2+\sqrt3)|00\rangle
		+(2\sqrt2-\sqrt3)|11\rangle}{\sqrt{22}}
	\]
	as the initially shared state.
	We set
	\[
	P_{\mathrm{A}_0\mathrm{A}}:=W_{\mathrm{A}_0\mathrm{A}},
	\quad
	Q_{\mathrm{B}\mathrm{B}_0}:=W_{\mathrm{B}\mathrm{B}_0},
	\]
	where $W$ is the SWAP operator.
	By construction, they are self-adjoint unitaries and satisfy $\|P_{\mathrm{A}_0\mathrm{A}}\|=\|Q_{\mathrm{B}\mathrm{B}_0}\|=1$.
	A direct calculation gives the q-input correlation $c^{(2)}_{\mathrm{q}\star}$ generated by the q-inputs \cref{eq:2input} and this target strategy as
	\[
	c^{(2)}_{\mathrm{q}\star}(s,t)
	=\langle\psi|\tau^s\otimes\omega^t|\psi\rangle
	=\frac{1019+5st}{1100}
	\quad(s,t\in\{+1,-1\}).
	\]
	It follows from \cref{eq:two-input-functional} that
	\[
	\mathcal D(c^{(2)}_{\mathrm{q}\star})
	=\frac{1019}{1100}+\frac5{44}
	=\frac{26}{25}>1.
	\]
	We combine this formula with \cref{eq:two-input-ME-bound} to observe that every maximally-entangled realization of $c^{(2)}_{\mathrm{q}\star}$ satisfies
	\begin{equation*}
		\|\widetilde P_{\mathrm{A}_0\mathrm{R}}\|\cdot\|\widetilde Q_{\mathrm{R}'\mathrm{B}_0}\|
		\geq\frac{26}{25}>1.
		\label{eq:two-input-amplification}
	\end{equation*}

	Although the above construction already shows that norm amplification is necessary with two quantum inputs, we give a three-input example that yields a stronger lower bound using similar methods in \cref{subsec:XOR,subsec:XOR2}.
	We first consider $m=n=3$; the case $\min\{m,n\}\geq3$ follows by appending additional quantum inputs to the input families.
	Let $\hi_{\mathrm{A}_0}\simeq\hi_{\mathrm{B}_0}\simeq\C^3$ and introduce Gell-Mann matrices
	\[
	X^1:=|0\rangle\langle1|+|1\rangle\langle0|,
	\quad
	X^2:=|0\rangle\langle2|+|2\rangle\langle0|.
	\]
	We take
	\begin{equation}
		\begin{aligned}
			\tau^0_{\mathrm{A}_0}&:=\frac{\1_{\mathrm{A}_0}}{3}, \quad&
			\tau^i_{\mathrm{A}_0}&:=\frac{\1_{\mathrm{A}_0}+X_{\mathrm{A}_0}^i}{3},\\
			\omega^0_{\mathrm{B}_0}&:=\frac{\1_{\mathrm{B}_0}}{3}, &
			\omega^i_{\mathrm{B}_0}&:=\frac{\1_{\mathrm{B}_0}+X_{\mathrm{B}_0}^i}{3}
		\end{aligned}
		\qquad (i=1,2)
		\label{eq:3input}
	\end{equation}
	as input states.
	Since $\{\1,X^1,X^2\}$ is linearly independent, these input families have $k_{\mathrm{A}_0}=k_{\mathrm{B}_0}=3$.
	For a q-input correlation $c_{\mathrm{q}}\equiv\{c_{\mathrm{q}}(s,t)\}_{s,t=0}^2$ generated by these inputs, we define
	\begin{equation*}
		\mathcal B(c_{\mathrm{q}})
		:=
		9\sum_{i=1,2}
		\left[
		c_{\mathrm{q}}(i,i)-c_{\mathrm{q}}(i,0)-c_{\mathrm{q}}(0,i)+c_{\mathrm{q}}(0,0)
		\right].
	\end{equation*}
	Since
	\[
	\begin{alignedat}{2}
		X_{\mathrm{A}_0}^i&=3(\tau^i_{\mathrm{A}_0}-\tau^0_{\mathrm{A}_0}),\quad&
		X_{\mathrm{B}_0}^i&=3(\omega^i_{\mathrm{B}_0}-\omega^0_{\mathrm{B}_0}),
	\end{alignedat}
	\]
	it holds for every strategy $(\rho_{\mathrm{AB}},P_{\mathrm{A}_0\mathrm{A}},Q_{\mathrm{B}\mathrm{B}_0})$ that
	\begin{equation}
		\mathcal B(c_{\mathrm q})
		=
		\Tr\left[
		(P_{\mathrm{A}_0\mathrm{A}}\otimes Q_{\mathrm{B}\mathrm{B}_0})
		\left(
		(X_{\mathrm{A}_0}^1\otimes X_{\mathrm{B}_0}^1+X_{\mathrm{A}_0}^2\otimes X_{\mathrm{B}_0}^2)
		\otimes\rho_{\mathrm{AB}}
		\right)
		\right].
		\label{eq:three-input-functional}
	\end{equation}
	Suppose now that $c_{\mathrm q}$ is reproduced using the maximally entangled state $|\Phi_d^+\rangle_{\mathrm{R}\mathrm{R}'}$ and self-adjoint operators $\widetilde P_{\mathrm{A}_0\mathrm{R}},\widetilde Q_{\mathrm{R}'\mathrm{B}_0}$.
	Defining
	\[
	M_{\mathrm R}^{i}
	:=
	\Tr_{\mathrm{A}_0}
	\left[
	\widetilde P_{\mathrm{A}_0\mathrm{R}}(X_{\mathrm{A}_0}^i\otimes\1_{\mathrm{R}})
	\right],
	\quad
	N_{\mathrm R'}^{i}
	:=
	\Tr_{\mathrm{B}_0}
	\left[
	\widetilde Q_{\mathrm{R}'\mathrm{B}_0}(\1_{\mathrm{R}'}\otimes X_{\mathrm{B}_0}^i)
	\right]
	\quad (i=1,2),
	\]
	and using the formula \cref{eq:ME_transpose}, we obtain
	\begin{equation*}
		\mathcal B(c_{\mathrm q})
		=
		\frac1d
		\sum_{i=1,2}\Tr[(M_{\mathrm R}^{i})^TN_{\mathrm R'}^{i}].
		\label{eq:three-input-ME}
	\end{equation*}
	We can apply the same argument as \cref{eq:HS} to bound the Hilbert-Schmidt norms of $M_{\mathrm R}^{i},N_{\mathrm R'}^{i}$, which results in
	\[
	\sum_{i=1,2}\|M_{\mathrm R}^{i}\|_{\rm HS}^2\le
	4d\|\widetilde P_{\mathrm{A}_0\mathrm{R}}\|^2,
	\quad
	\sum_{i=1,2}\|N_{\mathrm R'}^{i}\|_{\rm HS}^2
	\leq
	4d\|\widetilde Q_{\mathrm{R}'\mathrm{B}_0}\|^2.
	\]
	Hence, every maximally-entangled simulation satisfies
	\begin{align}
		|\mathcal B(c_{\mathrm q})|
		&\leq
		\frac1d
		\left(
		\sum_{i=1,2}\|M_{\mathrm R}^{i}\|_{\rm HS}^2
		\right)^{\!\frac{1}{2}}
		\left(
		\sum_{i=1,2}\|N_{\mathrm R'}^{i}\|_{\rm HS}^2
		\right)^{\!\frac{1}{2}}\notag\\
		&\leq
		4\|\widetilde P_{\mathrm{A}_0\mathrm{R}}\|\cdot
		\|\widetilde Q_{\mathrm{R}'\mathrm{B}_0}\|.
		\label{eq:three-input-ME-bound}
	\end{align}
	We now construct the target strategy.
	Let $\hi_{\mathrm{A}}\simeq\hi_{\mathrm{B}}\simeq\C^2$ and take
	\[
	|\psi_\theta\rangle_{\mathrm{AB}}
	:=
	\cos\theta\,|00\rangle+\sin\theta\,|11\rangle
	\quad(0<\theta<\pi/4)
	\]
	as the initially shared state.
	We set Alice's operator $P_{\mathrm{A}_0\mathrm{A}}$ as the self-adjoint unitary that exchanges
	\[
	\ket{0}_{\mathrm{A}_0}\ket{0}_{\mathrm{A}}
	\longleftrightarrow
	\ket{2}_{\mathrm{A}_0}\ket{0}_{\mathrm{A}},
	\quad
	\ket{0}_{\mathrm{A}_0}\ket{1}_{\mathrm{A}}
	\longleftrightarrow
	\ket{1}_{\mathrm{A}_0}\ket{0}_{\mathrm{A}},
	\]
	and leaves $\ket{1}_{\mathrm{A}_0}\ket{1}_{\mathrm{A}}$ and $\ket{2}_{\mathrm{A}_0}\ket{1}_{\mathrm{A}}$ invariant.
	Similarly, let Bob's $Q_{\mathrm{B}\mathrm{B}_0}$ exchange
	\[
	\ket{0}_{\mathrm{B}}\ket{0}_{\mathrm{B}_0}
	\longleftrightarrow
	\ket{0}_{\mathrm{B}}\ket{2}_{\mathrm{B}_0},
	\quad
	\ket{1}_{\mathrm{B}}\ket{0}_{\mathrm{B}_0}
	\longleftrightarrow
	\ket{0}_{\mathrm{B}}\ket{1}_{\mathrm{B}_0},
	\]
	and leave $\ket{1}_{\mathrm{B}}\ket{1}_{\mathrm{B}_0}$ and $\ket{1}_{\mathrm{B}}\ket{2}_{\mathrm{B}_0}$ invariant.
	By construction, they are self-adjoint unitaries and satisfy $\|P_{\mathrm{A}_0\mathrm{A}}\|=\|Q_{\mathrm{B}\mathrm{B}_0}\|=1$.
	A direct calculation gives
	\begin{align*}
		&\Tr_{\mathrm{A}_0}
		[P_{\mathrm{A}_0\mathrm{A}}(X_{\mathrm{A}_0}^1\otimes\1_{\mathrm{A}})]
		=
		\Tr_{\mathrm{B}_0}
		[Q_{\mathrm{B}\mathrm{B}_0}(\1_{\mathrm{B}}\otimes X_{\mathrm{B}_0}^1)]
		=
		\sigma_x
		\quad(=\ketbra{0}{1}+\ketbra{1}{0}),\\
		&\Tr_{\mathrm{A}_0}
		[P_{\mathrm{A}_0\mathrm{A}}(X_{\mathrm{A}_0}^2\otimes\1_{\mathrm{A}})]
		=
		\Tr_{\mathrm{B}_0}
		[Q_{\mathrm{B}\mathrm{B}_0}(\1_{\mathrm{B}}\otimes X_{\mathrm{B}_0}^2)]
		=
		2|0\rangle\langle0|.
	\end{align*}
	For the q-input correlation $c^{(3)}_{\mathrm{q}\star}$ generated by the target strategy $(|\psi_\theta\rangle\langle\psi_\theta|_{\mathrm{AB}},P_{\mathrm{A}_0\mathrm{A}},Q_{\mathrm{B}\mathrm{B}_0})$, it follows from \cref{eq:three-input-functional} that
	\[
	\begin{split}
		\mathcal B(c^{(3)}_{\mathrm{q}\star})
		&=
		\langle\psi_\theta|
		\left(
		\sigma_x\otimes\sigma_x
		+4|00\rangle\langle00|
		\right)
		|\psi_\theta\rangle\\
		&=
		2+2\cos(2\theta)+\sin(2\theta).
	\end{split}
	\]
	We combine this formula with \cref{eq:three-input-ME-bound} to observe that every maximally entangled realization of $c^{(3)}_{\mathrm{q}\star}$ satisfies
	\begin{equation}
		\|\widetilde P_{\mathrm{A}_0\mathrm{R}}\|\cdot
		\|\widetilde Q_{\mathrm{R}'\mathrm{B}_0}\|
		\geq
		\frac{2+2\cos(2\theta)+\sin(2\theta)}{4}.
		\label{eq:three-input-amplification}
	\end{equation}
	The right-hand side is maximized for $\tan(2\theta)=1/2$, yielding
	\[
	\|\widetilde P_{\mathrm{A}_0\mathrm{R}}\|\cdot
	\|\widetilde Q_{\mathrm{R}'\mathrm{B}_0}\|
	\geq
	\frac{2+\sqrt5}{4}
	>1.
	\]
	The construction extends immediately to four inputs.
	To see this, define another Gell-Mann matrix
	\[
	Y^1
	:=
	-\mathrm{i}
	\left(
	|0\rangle\langle1|-|1\rangle\langle0|
	\right)
	\]
	and add
	\begin{equation}
		\tau^3_{\mathrm{A}_0}:=\frac{\1_{\mathrm{A}_0}+Y_{\mathrm{A}_0}^1}{3},
		\quad
		\omega^3_{\mathrm{B}_0}:=\frac{\1_{\mathrm{B}_0}+Y_{\mathrm{B}_0}^1}{3}
		\label{eq:4input}
	\end{equation}
	to the input families \cref{eq:3input}.
	Since $\{\1,X^1,X^2,Y^1\}$ is linearly independent, the enlarged input families satisfy $k_{\mathrm{A}_0}=k_{\mathrm{B}_0}=4$.
	Using the same target strategy $(|\psi_\theta\rangle\langle\psi_\theta|_{\mathrm{AB}},P_{\mathrm{A}_0\mathrm{A}},Q_{\mathrm{B}\mathrm{B}_0})$ gives a four-input correlation $c^{(4)}_{\mathrm{q}\star}$ whose restriction to the first three inputs is $c^{(3)}_{\mathrm{q}\star}$.
	It follows that every maximally entangled simulation of $c^{(4)}_{\mathrm{q}\star}$ must also satisfy \cref{eq:three-input-amplification}.

	The above arguments can now be summarized as follows, which reinforces \cref{thm:spectral-amplification-necessary}.
	\begin{prop}[Norm amplification with two or more inputs]
		Let $m,n\in\N$ with $\min\{m,n\}\geq2$.
		There exist $m$ quantum inputs for Alice, $n$ quantum inputs for Bob, and a finite-dimensional target strategy $(\rho_{\mathrm{AB}},P_{\mathrm{A}_0\mathrm{A}},Q_{\mathrm{B}\mathrm{B}_0})$ satisfying $\|P_{\mathrm{A}_0\mathrm{A}}\|=\|Q_{\mathrm{B}\mathrm{B}_0}\|=1$ such that every simulation of the resulting q-input correlation using a maximally entangled state of arbitrary finite local dimension and self-adjoint operators $\widetilde P_{\mathrm{A}_0\mathrm{R}}$ and $\widetilde Q_{\mathrm{R}'\mathrm{B}_0}$ satisfies
		\[
		\|\widetilde P_{\mathrm{A}_0\mathrm{R}}\|\cdot
		\|\widetilde Q_{\mathrm{R}'\mathrm{B}_0}\|
		\geq
		\begin{cases}
			\frac{26}{25}, & \min\{m,n\}=2,\\[2mm]
			\frac{2+\sqrt5}{4}, & \min\{m,n\}\geq3.
		\end{cases}
		\]
		\label{prop:small-input-amplification}
	\end{prop}
	
	We finally remark that the above result can also be formulated in terms of the input-span dimensions $k_{\mathrm{A}_0},k_{\mathrm{B}_0}$ (see \cref{rem:input-span-dimension,rem:input-span-amplification}).
	The two-input families \cref{eq:2input} have $k_{\mathrm{A}_0}=k_{\mathrm{B}_0}=2$, while the three-input families \cref{eq:3input} have $k_{\mathrm{A}_0}=k_{\mathrm{B}_0}=3$.
	Appending the additional input \cref{eq:4input} to the latter families increases both input-span dimensions to four.
	Thus the norm lower bounds in \cref{prop:small-input-amplification} also hold with $\min\{m,n\}$ replaced by $k=\min\{k_{\mathrm{A}_0},k_{\mathrm{B}_0}\}$, similarly to the discussion in \cref{rem:input-span-amplification}.

	%%%%%%%%%%%%%%%%%%%%%%%%%
	%%%%%%%%%%%%%%%%%%%%%%%%%
	%%%%%%%%%%%%%%%%%%%%%%%%%
	%%%%%%%%%%%%%%%%%%%%%%%%%
	%%%%%%%%%%%%%%%%%%%%%%%%%
	%%%%%%%%%%%%%%%%%%%%%%%%%
	
	\section{Conclusion}
	\label{sec:summary}
	
	We have derived a Tsirelson-type theorem for q-input Bell correlations and investigated the dimension and spectral costs of simulating these correlations with maximally entangled states.
	\cref{thm:Bus-Tsirel} guarantees that every finite-dimensional q-input correlation generated from $m$ and $n$ quantum inputs can be reproduced exactly, for the same input families, using a maximally entangled state of local dimension $r=\lceil\sqrt{\min\{m,n\}}\rceil$.
	This dimension is optimal, and the local operators can be chosen with a product of norms at most $2r^2$.
	Both bounds can also be refined in terms of the real dimensions of the local input spans.
	On the other hand, \cref{thm:spectral-amplification-necessary} shows that norm amplification is generally unavoidable.
	More specifically, the required spectral cost can grow with the number of quantum inputs, independently of the local dimension of the maximally entangled state.
	Furthermore, \cref{prop:small-input-amplification} establishes that norm amplification is necessary even with two quantum inputs on each side, whereas it can always be avoided when $\min\{m,n\}=1$.
	While Tsirelson's theorem gives an exponential dimension bound in the number of measurement settings, our result yields a polynomial bound in the number of quantum inputs at the expense of preserving the operator-norm constraints.
	This distinction highlights the importance of spectral constraints in understanding the representation of quantum correlations.

	An important open problem is to determine the optimal spectral cost by closing the gap between the $O(r^2)$ upper bound and the $\Omega(r)$ lower bound.
	It would also be interesting to understand how the optimal spectral cost depends on the local dimension of the maximally entangled state.
	Another direction is to investigate whether the Clifford-algebraic structure and the characterization of extremal correlations in Tsirelson's original theorem \cite{Tsirelson1987} have analogues in the q-input setting, and how they relate to norm amplification.
	Finally, exploring the operational implications of the dimension and spectral costs in quantum information processing would be an interesting direction for future research.

	\section*{Acknowledgments}
	R.T. thanks Andr\'es F. Ducuara for fruitful discussions.
	R.T. acknowledges support from JST COI-NEXT program Grant No. JPMJPF2014, and JSPS KAKENHI Grant No. JP25K17314.
	T.M. acknowledges support from JSPS KAKENHI Grant No. JP26K06918.

	\section*{\NoCaseChange{AI Statement}}
		The authors used ChatGPT (OpenAI) to polish the language, simplify the proof of \cref{thm:Bus-Tsirel}, and assist in constructing explicit examples for \cref{prop:small-input-amplification}.
		All mathematical arguments and text revisions were independently verified by the authors, who remain solely responsible for the content of the paper.

	%%%%%%%%%%%%%%
	%\bibliographystyle{hieeetr} 
	\bibliography{BNL_ref.bib}
	
\end{document}